\documentclass[11pt]{article}
\newcommand{\ARXIV}{}
\usepackage[T1]{fontenc}
\usepackage[utf8]{inputenc}
\usepackage{lmodern}
\usepackage{microtype}
\usepackage[letterpaper,margin=1in]{geometry}
\usepackage{graphicx}
\usepackage{tikz}
\usetikzlibrary{arrows.meta}
\usepackage{enumitem}
\usepackage{url}
\usepackage{authblk}

\usepackage{amsmath}
\usepackage{amssymb}          
\usepackage{amsthm}           
\usepackage{graphicx}         
\usepackage{multirow}         
\usepackage{booktabs}         
\usepackage{algorithm}        
\usepackage{algpseudocode}    
\usepackage[round]{natbib}    

\newtheorem{theorem}{Theorem}[section]      
\newtheorem{lemma}[theorem]{Lemma}
\newtheorem{proposition}[theorem]{Proposition}
\newtheorem{corollary}[theorem]{Corollary}
\theoremstyle{definition}
\newtheorem{definition}[theorem]{Definition}
\newtheorem{assumption}{Assumption}         
\theoremstyle{remark}

\theoremstyle{plain}          
\numberwithin{equation}{section}            

\makeatletter
\newenvironment{restated}[2]{%
  \def\rst@env{#1}%
  \ifcsname c@#1\endcsname\def\rst@ctr{#1}\else\def\rst@ctr{theorem}\fi
  \expandafter\renewcommand\csname the\rst@ctr\endcsname{\ref{#2}}%
  \addtocounter{\rst@ctr}{-1}%
  \csname #1\endcsname}%
 {\csname end\rst@env\endcsname}
\makeatother

\newcommand{\R}{\mathbb{R}}
\newcommand{\Sph}{\mathbb{S}^{d-1}}
\newcommand{\Hs}[1]{\mathcal{H}^{#1}}       
\newcommand{\bdP}{\partial P}
\newcommand{\reg}{\partial P^{\mathrm{reg}}}
\newcommand{\skel}{\mathcal{S}}             
\newcommand{\meas}{\mathcal{A}}             
\newcommand{\Hem}[1]{\mathbb{H}_{#1}}       
\newcommand{\TV}{\mathrm{TV}}
\newcommand{\word}{\omega}
\DeclareMathOperator{\relint}{relint}
\DeclareMathOperator{\interior}{int}

\newcommand{\sO}{\widetilde{\mathcal{O}}}   
\newcommand{\OO}{\mathcal{O}}

\newcommand{\AssPStatement}{%
$P=\{x\in\R^d:\ a_i^\top x\le b_i,\ i=1,\dots,m\}$ with $d\ge 2$,
$\|a_i\|=1$ for all $i$, $P$ bounded, $\interior P\neq\emptyset$, and the
description irredundant: writing $H_i:=\{x:a_i^\top x=b_i\}$ and
$F_i:=P\cap H_i$, every $F_i$ is a facet, i.e.\ $\dim F_i=d-1$, and no
inequality is repeated.  The hyperplanes $H_1,\dots,H_m$ are then pairwise
distinct: $H_i=H_j$ with unit normals forces $(a_j,b_j)=\pm(a_i,b_i)$,
where the sign $-$ would give $P\subseteq H_i$, contradicting
$\interior P\neq\emptyset$, and the sign $+$ is a repeated inequality.
Consequently $m\ge d+1\ge 3$: if $m\le d$ the recession cone
$\{v:\ a_i^\top v\le0,\ i\le m\}$ would contain a nonzero vector,
contradicting boundedness.}

\newcommand{\ThmMainStatement}{%
Let Assumption~\ref{ass:P} hold and fix $\lambda>0$, $r^\ast\ge1$.  Then
the BSB chain $(X_n)_{n\ge0}$ on $\reg$:
\begin{enumerate}
\item[(i)] is almost surely well defined for all times and remains in
$\reg$;
\item[(ii)] is reversible with respect to the uniform boundary measure
$\sigma$, which is stationary;
\item[(iii)] is $\sigma$-irreducible, aperiodic, and Harris recurrent;
\item[(iv)] has $\sigma$ as its \emph{unique} stationary distribution, and
for \emph{every} starting point $x\in\reg$,
\[
\big\|K^n(x,\cdot)-\sigma\big\|_{\TV}\;\longrightarrow\;0
\quad (n\to\infty).
\]
\end{enumerate}
Moreover, for every $h\in L^1(\sigma)$ and every starting point
$x\in\reg$, $\frac1n\sum_{i=1}^n h(X_i)\to\sigma(h)$ almost surely.}

\usepackage[hypertexnames=false,colorlinks=true,linkcolor=blue!60!black,citecolor=blue!60!black,urlcolor=blue!60!black]{hyperref}

\title{The Billiard Shake-and-Bake Algorithm for Uniform Sampling\\ on the Boundary of Convex Polytopes}
\author[1]{Iva Jankovi\'c}
\author[2]{Apostolos Chalkis}
\author[2,3]{Elias Tsigaridas}
\author[2,4]{Vissarion Fisikopoulos}
\affil[1]{University of Edinburgh}
\affil[2]{GeomScale}
\affil[3]{Inria Paris and IMJ-PRG, Sorbonne Universit\'{e}, France}
\affil[4]{National and Kapodistrian University of Athens}
\date{}

\begin{document}

\maketitle

\begin{abstract}

We present algorithmic and implementation advances for sampling uniformly from the boundary of a convex polytope. The problem is fundamental, with roots in optimization, where 
  it was used to identify nonredundant constraints. It has recently found new applications in genome-scale metabolic modelling, where boundary points are flux states at which at 
  least one reaction operates at a bound. These applications require polytopes of high dimension and complexity, which are beyond the reach of existing tools. The established 
  method, Shake-and-Bake, moves along a single chord per step, so consecutive samples remain strongly correlated in high dimension. 
  
  We introduce Billiard Shake-and-Bake (BSB), which replaces the single chord with a 
  billiard trajectory that reflects off the facets a random number of times. We prove that BSB is reversible with respect to the uniform boundary measure and converges to it in 
  total variation from every regular starting point. We provide efficient open-source implementations of BSB and of Shake-and-Bake. On 16 genome-scale metabolic models spanning dimensions 24 to 635, BSB reaches the target on every model in under 40 seconds of sampling time, while even our improved Shake-and-Bake reaches the same target on only 9 of 16 within one hour; where both 
  succeed, BSB is $9.5$--$459\times$ faster. This enables us to sample, to our knowledge for the first time, the boundaries of the human metabolic reconstructions Recon1, Recon2 and Recon3D
  (up to $d = 4861$).

\end{abstract}

\section{Introduction}
\label{sec:intro}

 Sampling uniformly from the boundary of a convex polytope is a basic primitive
  with roots in optimization, where random boundary points were first used to
  identify the nonredundant constraints of a feasible
  region~\citep{smith1981random,berbee1987hit};
  this was later formalized as the
  Shake-and-Bake family of Markov chains~\citep{Boender91}. The problem is not a
  special case of interior sampling: the boundary has zero volume, so a sampler
  designed for the interior almost never produces a point on it. Three decades
  on, Shake-and-Bake remains the established method even though its explicit convergence rate is still open. We are aware of only one
  implementation in a general-purpose library~\citep{hitandrun}.

  Sampling from the boundary has recently acquired a new and demanding application in systems
  biology. To understand the complexity of cellular metabolism, genome-scale metabolic models (GEMs) were developed. They describe the metabolic reactions that an organism uses and, under standard modelling assumptions, the
  feasible combinations of reaction rates form a high-dimensional convex polytope, i.e., flux polytope
  (Sec.~\ref{sec:background}). Instead of selecting a single solution by optimizing an objective, random sampling of metabolic polytopes generates many feasible states and reveals the structure of the solution space. Recent developments have made sampling the interior of these
  polytopes practical at genome scale (Sec.~\ref{sec:related}). The boundary
  has received far less attention, even though the limiting states live there: a
  boundary point is a flux state where at least one reaction operates at a
  bound. 

  Existing boundary samplers cannot handle such polytopes. Shake-and-Bake moves
  along a single chord per step. So consecutive samples remain strongly
  correlated in high dimension; its only existing implementation
    does not reach our diagnostic target within 30 minutes already at
    $d\approx150$ on simplices and Birkhoff polytopes
    (Sec.~\ref{sec:setup}). On the other hand, genome-scale models reach several thousand.

Our contributions are the following:
  \vspace{-0.1cm}
  \begin{itemize}[label=--]
  \vspace{-0.15cm}
  \item \textit{Billiard Shake-and-Bake (BSB)}, a new Markov chain for uniform
        sampling from the boundary of a bounded convex polytope
        (Sec.~\ref{sec:bsb}). Like Shake-and-Bake, each step shoots a ray from
        the current boundary point into the polytope; but instead of stopping
        where the ray first meets the boundary, BSB lets it continue as a
        billiard, reflecting off the facets a random number of times, and moves
        to the point where it finally lands.
        Thus, a single step can travel
        across the polytope several times, so consecutive samples are far less
        correlated. With zero reflections BSB reduces to Shake-and-Bake.
  \vspace{-0.1cm}
  
  \item \textit{BSB converges to the uniform distribution} (Theorem~\ref{thm:main}; its proof in
        Appendix~\ref{app:proof}): the uniform distribution on the boundary is
        its stationary distribution, with no discretization error and no
        Metropolis correction; the chain is reversible, ergodic, and converges
        in total variation from \emph{every} regular starting point.   \vspace{-0.2cm}

\item \textit{An implementation} of both Shake-and-Bake and BSB in a
      general-purpose C++ sampling library~\citep{volesti21}, using an
      amortization that makes each reflection after the first cost $\OO(m)$ rather than $\OO(md)$.
      \vspace{-0.1cm}

\item \textit{An evaluation on genome-scale metabolic and synthetic polytopes}
      (Sec.~\ref{sec:experiments}). Under an identical stopping rule and a
      one-hour budget, BSB reaches the target on all 16 metabolic polytopes; Shake-and-Bake reaches
      it on 9, even when granted its better configuration on each instance.
      When both finish, BSB is between $9.5\times$ and $459\times$ faster. On 
      these polytopes, which are rounded into approximate John position before
      sampling, BSB needs on the order of ten chain steps per effectively
      independent point across the whole dimension range, against several
      hundred to several thousand for Shake-and-Bake.
\end{itemize}

\subsection{Constraint-based analysis of metabolic models}
\label{sec:gem-related}

Whether a flux state lies in the interior or on the boundary matters when the
feasible region changes under genetic or environmental perturbations. Such perturbations can tighten, remove,
or  alter the constraints defining the metabolic polytope, and their
effect may therefore be reflected in its boundary. Flux Cone Learning (FCL),
for example, showed that samples from gene-deletion models can predict
  experimental gene essentiality and metabolite production~\citep{Merzbacher2025}.
  For FCL, the goal is to explore how gene deletions change the feasible
flux region and which reaction bounds are active. On highly anisotropic
polytopes, sampling in proportion to original surface area can spend most
of a fixed budget on a few large facets. Rounding preserves feasible
flux states and active bounds when draws are mapped back, but can give
otherwise rarely visited bounds a larger share of the draws. This
motivates the rounded-boundary target in Section~\ref{sec:setup}.

Boundary sampling also provides information that is different from standard
constraint-based analyses. Flux Balance Analysis selects a feasible state by
optimizing an objective, while Flux Variability Analysis reports the minimum
and maximum value attainable by each reaction individually
\citep{orth2010flux,moyer_flux_2026}. Neither describes how limiting feasible states
are distributed jointly across the boundary. This motivates the problem we
consider here: sampling boundary states uniformly.

\subsection{Interior sampling}
\label{sec:related}
Every sampler used for metabolic models draws from the interior: Artificial
Centering Hit-and-Run~\citep{kaufman1998direction} and Coordinate Hit-and-Run
with Rounding~\citep{haraldsdottir2017chrr} are the established choices, the
latter shipping in the COBRA toolbox~\citep{heirendt2019creation};
\texttt{dingo}~\citep{dingo} exposes a multiphase scheme; and Constrained
Riemannian HMC~\citep{KookLeeShenVempala22} is the current practical frontier,
sampling Recon3D at $d=5335$ in tens of seconds per effective sample. Rounding
is handled separately by \texttt{PolyRound}~\citep{PolyRound}, and libraries
such as \texttt{hopsy}~\citep{hopsy}, \texttt{polyrun}~\citep{Ciomek21polyrun}
and \texttt{PolytopeWalk}~\citep{PolytopeWalk25} collect these walks. 
The often-repeated claim that flux sampling is capped at a few thousand
dimensions is now out of date, the binding constraint at genome scale being the
available reconstructions rather than the sampler. The mixing-time theory for interior walks has moved quickly, and it is the
backdrop against which a boundary result should be read. For a polytope given by
$m$ inequalities in $\R^d$ the sharpest bounds are barrier-based: Riemannian HMC
mixes in $\sO(m^{1/3}d^{4/3})$ steps~\citep{Gatmiry24}, improving the
$\sO(md^{2/3})$ log-barrier bound of~\citet{VempalaRiem18}, and a Dikin walk with
a Lee--Sidford metric reaches $d^{2.25}$ for exponential
sampling~\citep{Kook26dikin}, improving the John walk of~\citet{Chen18}. In the
membership-oracle model, In-and-Out attains the ball walk's $\sO(d^2)$ query
complexity in R\'enyi divergence~\citep{KookVempalaZhang24}. Coordinate
Hit-and-Run was shown to mix in $\OO^*(d^9R^2/r^2)$~\citep{Laddha20}, with a
concurrent $\OO^*(d^7R_1^4)$ bound in a different
parameterisation~\citep{Narayanan20} and rapid mixing from a cold start
following~\citep{NarayananRajaramanSrivastava24}. 

The trajectory mechanism of BSB stems from the Billiard
Walk~\citep{Gryazina14}, which follows a straight path inside a convex body,
reflecting specularly, until a sampled trajectory length is exhausted; Gryazina
and Polyak prove asymptotic convergence without a rate. A closely related
billiard-type walk that reflects a whole segment is bounded as a corollary of
the Reflective HMC analysis~\citep{ccp-jocg-2022,ReHMC23}, and reflections have
been generalised to curved domains~\citep{Bachelard23}. These methods target distributions in the interior. BSB also travels
through the interior, but its Markov chain records only boundary hits
and targets surface measure.

\subsection{Uniform sampling on the boundary}
\label{sec:boundary}

Since the boundary has zero volume, rejection from the interior is useless and
  a boundary sampler must be constructed to respect surface measure directly.
  In the \emph{Shake-and-Bake} family~\citep{Boender91}, from a boundary point, a
  direction is drawn into the interior and the chain moves to the point where that
  ray next meets $\bdP$; the direction law is chosen so that the stationary
  distribution is uniform with respect to surface measure. The original variant
  draws the direction uniformly and accepts with a probability given by the ratio
  of the cosines of the incidence angles at the two points~\citep{Boender91}; a
  \emph{limping} variant modifies the acceptance rule; and the \emph{running}
  variant removes rejection entirely by drawing the direction from a
  cosine-weighted law relative to the current facet's normal, so every proposal is
  accepted~\citep{romeijn1991}. The running variant is both the fastest of the
  three in practice and the one BSB generalises, and its acceptance-free
  construction matters at scale: the limping variant's expected acceptance
  probability is $\Theta(d^{-1/2})$, so it rejects almost everything in high
  dimension~\citep{romeijn1991}. The family was extended by~\citet{Romeijn98} to
  arbitrary absolutely continuous boundary targets and adapted
  by~\citet{Chan20complement} to the complement of a polyhedron.
  
  All three variants converge to the uniform distribution on
  $\bdP$~\citep{Boender91,romeijn1991}. \citet{Comets09billiards} obtain
  exponential ergodicity, with reversibility and a uniform stationary law under
  the cosine reflection rule, for boundaries that are merely locally Lipschitz and
  almost everywhere $C^1$, a class containing polytopes; recurrence in unbounded
  domains is treated by~\citet{CostaMenshikovWade23}. An explicit rate of
  convergence, however, is still open, a problem posed by~\citet{romeijn1991}. It
  is partially answered by~\citet{Dieker15}, who analyse Running Shake-and-Bake as
  a stochastic billiard and give a mixing bound in terms of the dimension, the
  diameter and an upper bound on the boundary's curvature, an assumption no
  polytope satisfies, since it requires an inscribed tangent ball at every
  boundary point. The same curvature restriction applies to the planar refinement
  of~\citet{Fetique19} and to the geodesic walk of~\citet{MangoubiSmith18}. What
  is missing is a mixing-time bound with explicit dependence on $d$ and $m$ for a
  polytope boundary.

\section{Billiard Shake-and-Bake}
\label{sec:bsb}

\subsection{Polytopes and  metabolic models}
\label{sec:background}

A GEM is represented by a stoichiometric matrix
  $S\in\R^{n_{\mathrm{met}}\times n_{\mathrm{rxn}}}$, and a flux vector
  $y\in\R^{n_{\mathrm{rxn}}}$ collects the reaction rates. Steady-state mass
  balance and reaction bounds define the feasible set
  \[
      \mathcal F=\{y\in\R^{n_{\mathrm{rxn}}}:\ Sy=0,\ y_{lb}\le y\le y_{ub}\},
  \]
which lies in an affine subspace of the flux space. Let $y_0\in\mathcal F$
and let the columns of $N$ form an orthonormal basis for the direction
space of $\operatorname{aff}(\mathcal F)$. Before scaling and rounding,
write $y=y_0+Nx$. The flux bounds become
\[
    P=\{x\in\R^d:Ax\le b\},\,
    A=\begin{pmatrix}N\\-N\end{pmatrix},\,
    b=\begin{pmatrix}y_{ub}-y_0\\y_0-y_{lb}\end{pmatrix}
\]
before redundant inequalities are removed. We index the retained inequalities
as $a_i^\top x\le b_i$, $i=1,\ldots,m$, as in Assumption~\ref{ass:P}.
The map preserves Euclidean distances in the affine hull and sends the
boundary of $P$ to the relative boundary of $\mathcal F$.
  Rescaling each inequality, we take $\|a_i\|=1$, and write
  $F_i:=P\cap\{x:a_i^\top x=b_i\}$ for the facets of $P$. The boundary
  points with exactly one active inequality form the \emph{regular boundary}
  $\reg:=\bigcup_i\relint F_i$; at $x\in\relint F_i$ we write $n_x:=a_i$ for
  the unit outward normal.
  Rather than introducing general polytopes first and the metabolic polytopes of
  our experiments afterwards, we present the setting directly for genome-scale
  metabolic models. Nothing in the algorithm or in its analysis depends on this
  origin: the reader may take $A$ and $b$ to be arbitrary as long as $P$ is bounded.

\subsection{The walk}
\label{sec:bsb-walk}
Running Shake-and-Bake moves along a single chord: from a boundary point it
draws one cosine-weighted direction into the interior and accepts wherever that
chord next meets $\bdP$. The chain converges to the uniform distribution, but
each step is a single chord,
so consecutive samples stay close on the surface and the walk decorrelates
slowly on the long, thin polytopes of Section~\ref{sec:background}.

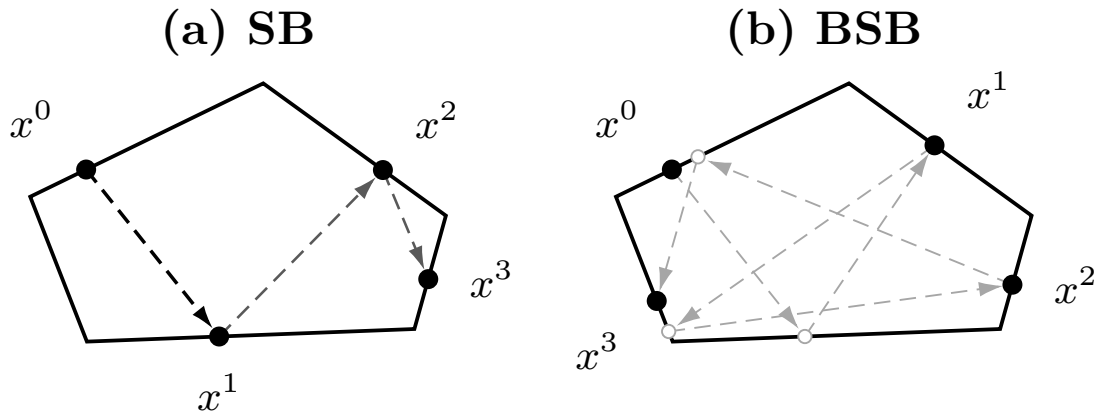
\begin{figure}[h!]
\centering
\resizebox{0.45\textwidth}{!}{%
\begin{tikzpicture}[
    x=0.94cm,y=0.94cm,
    poly/.style={line width=0.8pt},
    traj/.style={
        line width=0.55pt,
        dash pattern=on 3.5pt off 2pt,
        -{Latex[length=1.8mm,width=1.1mm]},
        shorten >=2pt
    },
    first/.style={traj,black,line width=0.75pt},
    later/.style={traj,black!65},
    reflected/.style={
        traj,draw=black!35,line width=0.4pt
    },
    state/.style={
        circle,fill=black,inner sep=1.5pt
    },
    refl/.style={
        circle,draw=black!35,fill=white,
        line width=0.4pt,inner sep=1pt
    },
    every node/.style={font=\footnotesize}
]

\node[font=\bfseries\small] at (-0.2,1.66) {(a) SB};

\coordinate (L0) at (-1.40,-0.80);
\coordinate (L1) at ( 1.20,-0.70);
\coordinate (L2) at ( 1.45, 0.20);
\coordinate (L3) at ( 0.00, 1.25);
\coordinate (L4) at (-1.85, 0.35);

\draw[poly] (L0)--(L1)--(L2)--(L3)--(L4)--cycle;

\coordinate (sx0) at (-1.40600000, 0.56600000);
\coordinate (sx1) at (-0.35000000,-0.75961538);
\coordinate (sx2) at ( 0.95000000, 0.56206897);
\coordinate (sx3) at ( 1.31000000,-0.30400000);

\draw[first] (sx0)--(sx1);
\draw[later] (sx1)--(sx2);
\draw[later] (sx2)--(sx3);

\foreach \k in {0,...,3} {
    \node[state] at (sx\k) {};
}

\node[above left,xshift=-3pt,yshift=3pt]
    at (sx0) {$x^0$};
\node[below,yshift=-4pt]
    at (sx1) {$x^1$};
\node[above right,xshift=3pt,yshift=3pt]
    at (sx2) {$x^2$};
\node[right,xshift=5pt]
    at (sx3) {$x^3$};

\begin{scope}[shift={(4.65,0)}]

\node[font=\bfseries\small] at (-0.2,1.66) {(b) BSB};

\coordinate (R0) at (-1.40,-0.80);
\coordinate (R1) at ( 1.20,-0.70);
\coordinate (R2) at ( 1.45, 0.20);
\coordinate (R3) at ( 0.00, 1.25);
\coordinate (R4) at (-1.85, 0.35);

\draw[poly] (R0)--(R1)--(R2)--(R3)--(R4)--cycle;

\coordinate (bx0) at (-1.40600000, 0.56600000);
\coordinate (bx1) at ( 0.67907066, 0.75825918);
\coordinate (bx2) at ( 1.29770584,-0.34825897);
\coordinate (bx3) at (-1.52627893,-0.47728718);

\coordinate (q1) at (-0.35000000,-0.75961538);
\coordinate (q2) at (-1.43153016,-0.71942291);
\coordinate (q3) at (-1.19851925, 0.66693658);

\draw[reflected] (bx0)--(q1);
\draw[reflected] (q1)--(bx1);

\draw[reflected] (bx1)--(q2);
\draw[reflected] (q2)--(bx2);

\draw[reflected] (bx2)--(q3);
\draw[reflected] (q3)--(bx3);

\foreach \k in {1,...,3} {
    \node[refl] at (q\k) {};
}
\foreach \k in {0,...,3} {
    \node[state] at (bx\k) {};
}

\node[above left,xshift=-3pt,yshift=3pt]
    at (bx0) {$x^0$};
\node[above right,xshift=3pt,yshift=4pt]
    at (bx1) {$x^1$};
\node[right,xshift=5pt]
    at (bx2) {$x^2$};
\node[below left,xshift=-4pt,yshift=-3pt]
    at (bx3) {$x^3$};

\end{scope}

\end{tikzpicture}%
}
\caption{Schematic comparison of Shake-and-Bake (SB) and
Billiard Shake-and-Bake (BSB), showing four retained boundary
states per sampler. }
\label{fig:sb-bsb}
\end{figure}

In contrast, BSB keeps the cosine-weighted departure law but
replaces the single chord with a \emph{billiard trajectory}, i.e.\ the ray reflects off the facets it meets, specularly, a random number of times, called \emph{budget}, before the walk stops and reports where it landed. The chords pass through the interior, but only the final boundary hit
is recorded. The intervening reflections let a transition travel across
the polytope multiple times. Setting the budget to zero recovers Running Shake-and-Bake exactly.

Algorithm~\ref{alg:bsb} describes one step of the BSB. 
We fix a rate $\lambda>0$ of the truncated exponential law used to draw the reflection budget and an integer \emph{cap} $r^\ast\ge1$ that bounds the budget.  
There are three features that carry the analysis.

The first is that the budget is drawn before anything else, from a law that does
not depend on the current point. This is not a presentational choice:
state-independence of the weights $p_k:=\Pr(r=k)$ is exactly what lets the
reversibility of each fixed-budget kernel pass to their mixture
(Corollary~\ref{cor:reversible}), and $p_0>0$ is what makes the chain
$\sigma$-irreducible (Proposition~\ref{prop:twostep}). Any state-independent
mass function on $\{0,\dots,r^\ast-1\}$ with $p_0>0$ would serve equally well.

The particular law we use tilts towards long budgets. Write
$s:=\lfloor(1-z)\,r^\ast\rfloor$, so that $r=\max(s-1,0)$. As the
truncated-exponential density $g_\lambda$ is strictly decreasing and the event
$\{s=k\}$ pulls $z$ towards $0$ as $k$ grows, the weights $q_k:=\Pr(s=k)$
satisfy $q_0<q_1<\cdots<q_{r^\ast-1}$, with
$q_{r^\ast-1}/q_0=e^{\lambda(r^\ast-1)/r^\ast}$. The budget weights are
therefore $p_0=q_0+q_1$ and $p_k=q_{k+1}$ for $1\le k\le r^\ast-2$: apart from
$p_0$, which collects the two lowest values of $s$, longer budgets are
favoured, not penalised. The tilt is mild rather than concentrating: at the
$\lambda=1$ we use throughout, $r$ is close to uniform on
$\{0,\dots,r^\ast-2\}$ with mean $\approx0.58\,r^\ast-1.5$; note in particular
that $r^\ast$ is a \emph{cap}, not the realized number of reflections. Its direction
is nonetheless deliberate, and is the opposite of the Billiard Walk
of~\citet{Gryazina14}, which samples a trajectory \emph{length} from an
exponential law and  favours short paths.

The third feature follows from fixing the budget in advance: every step
completes. Where the Billiard Walk must abandon and restart a step whenever its
reflection cap is exceeded before the sampled length is used up, BSB always
spends exactly the budget it drew, so no step is rejected and the kernel carries
no holding atom at $x$. The one exception is a null event --- if some hit lands
on the $(d-2)$-skeleton, where two or more constraints are active, the step
returns $x$ unchanged --- which makes the output defined for every draw and, being null, affects nothing in the analysis.

\begin{algorithm}[t]
\caption{One Billiard Shake-and-Bake step}
\label{alg:bsb}
\begin{algorithmic}[1]
\Require regular boundary point $x\in\reg$; cap $r^\ast\ge1$; rate $\lambda>0$
\Ensure next state $x'\in\reg$
\State \textbf{Budget.} Draw $z\sim\mathrm{TruncExp}(\lambda;[0,1])$, with
       density $g_\lambda(t)=\lambda e^{-\lambda t}/(1-e^{-\lambda})$ on
       $[0,1]$; set $r\gets\max(\lfloor(1-z)\,r^\ast\rfloor-1,\,0)$
\State \textbf{Direction.} Draw $u$ uniformly on the unit sphere of
       $n_x^{\perp}$ and $U\sim\mathrm{Unif}(0,1)$; set $\rho\gets U^{1/(d-1)}$
       and
       $v_0\gets\rho\,u-\sqrt{1-\rho^{2}}\;n_x$
\State $x_0\gets x$
\For{$k=1,\dots,r+1$}
  \State $\displaystyle
         \ell_k\gets\min\Big\{\tfrac{b_i-a_i^\top x_{k-1}}{a_i^\top v_{k-1}}
         \;:\; a_i^\top v_{k-1}>0\Big\}$,\quad
         $j_k$ a minimizing index
  \State $x_k\gets x_{k-1}+\ell_k\,v_{k-1}$
  \If{$k\le r$}
    \State $v_k\gets v_{k-1}-2\,(a_{j_k}^\top v_{k-1})\,a_{j_k}$
           \Comment{specular reflection}
  \EndIf
\EndFor
\State \Return $x'\gets x_{r+1}$
\end{algorithmic}
\end{algorithm}

The draws $(z,U,u)$ are independent of one another and of the past, and the
chain is $X_{n+1}:=x'(X_n)$ with fresh randomness at each step. Step~2 places
$v_0$ in the inward hemisphere almost surely, and the minimum in step~5 is over
a nonempty set: a direction with $a_i^\top v\le0$ for every $i$ would lie in
the recession cone of $P$, which is trivial because $P$ is bounded. Note that
$r$ reflections produce $r+1$ hits, so the step reports $x_{r+1}$.

\subsection{Convergence}
\label{sec:bsb-convergence}

BSB converges from every regular starting point to uniform Euclidean
surface measure on the boundary of its input polytope. This target
requires no Metropolis correction.

\begin{assumption}\label{ass:P}
\AssPStatement
\end{assumption}

Write $K$ for the transition kernel of the BSB chain, so that $K^n(x,\cdot)$ is
the law of $X_n$ when $X_0=x$, and $\sigma$ for the uniform (normalized
surface) measure on $\bdP$.

\begin{theorem}[Convergence of Billiard Shake-and-Bake]\label{thm:main}
\ThmMainStatement
\end{theorem}

\begin{proof}[Proof sketch]
Unfolding the billiard path by successive reflections straightens a trajectory
with $r$ bounces into a single ray; along it the only degeneracy---a hit on the
$(d-2)$-skeleton---is the radial projection of a set of finite $\Hs{d-2}$
measure and so is null in the direction, which gives~(i). In the unfolded
picture one change of variables yields, for each reflection word, an explicit transition density for each reflection word, which reversing the billiard path shows to be symmetric, and the state-independence
of the budget weights passes that symmetry to the mixture kernel, giving~(ii).
Two zero-reflection chords through an auxiliary facet reach every set of
positive surface measure from every regular point, which gives
$\sigma$-irreducibility; since $K(x,\cdot)\ll\sigma$ together with two-step positivity, no periodic decomposition
can exist, and Harris recurrence follows, giving~(iii). Parts~(i)--(iii) are
then exactly the hypotheses of the convergence theorem of \citet{tierney1994}
and of the law of large numbers of \citet[Theorem~17.0.1]{meyn_tweedie}, which
give~(iv). The full argument is Appendix~\ref{app:proof}.
\end{proof}

Two things Theorem~\ref{thm:main} does \emph{not} claim are worth stating
plainly. It is an asymptotic result: 
it does not bound the mixing-time and the convergence rate.
So, it cannot justify any particular choice of $r^\ast$ or any
finite-sample claim; we settle them empirically in
Section~\ref{sec:experiments}. 
Also, it does not estimate how the cost of a step
grows with $r^\ast$; this is a separate, and in practice binding, issue.

\section{Experiments}
\label{sec:experiments}

\subsection{Implementation}
\label{sec:impl}

We implement both Shake-and-Bake and BSB in C++ inside
\texttt{volesti}~\citep{volesti21}, an existing open-source library for
high-dimensional sampling and volume computation, which supplies the polytope
representations, the boundary oracle and interfaces to Python and R. Appendix~\ref{app:reproduce} explains how to reproduce the experiments. The
samplers are modular, with the walk logic separated from the polytope-specific
operations, so the same code runs against either a dense or a sparse constraint
matrix.
Which of the two applies is decided by how the flux polytope is built, and for
metabolic networks the answer is dense.
Although $S$ is very
sparse, a basis of its null space is not, so $A$ is \emph{dense} --- every
experiment reported here therefore exercises the dense path, and the facet
counts $m$ in Tables~\ref{tab:runtime_both},~\ref{tab:runtime_sb_fail} are what remains after redundant rows of
$A$ are removed and the polytope is rounded.

The cost of a BSB step is dominated by the boundary oracle. Computed naively,
each of the $r+1$ ray--facet intersections costs $\OO(md)$, for $\OO(r^\ast md)$
per step. We use the amortization of \citet{CFTZ-socg-21}, developed there for
the Billiard Walk: after an $\OO(m^2d)$ preprocessing pass that forms the Gram
matrix of the facet normals, the inner products $a_i^\top x$ and $a_i^\top v$
are carried across reflections and updated incrementally rather than recomputed,
so every reflection after the first costs $\OO(m)$ instead of $\OO(md)$. In
their notation the amortized per-step cost is $\OO((\rho+d)k)$ for a reflection
cap $\rho$ over $k$ facets in dimension $d$; in ours this reads
$\OO((r^\ast+d)\,m)$, against $\OO(r^\ast md)$ for the naive version. Caching
the normal of the current facet likewise makes direction generation
$\OO(d)$.

The one parameter a user must choose is the cap $r^\ast$. 
By fixing $\lambda=1$ we tune the cap on a set of metabolic models and we adopt $r^\ast=0.75\,d$ as the default (see Section~\ref{sec:budget}). For context, the Billiard Walk of \citet{Gryazina14} caps reflections
at $10d$, an order of magnitude more, which on our models is well past the point where the cost per sample starts rising again.

\subsection{Benchmarks and protocol}
\label{sec:setup}

\paragraph{Polytopes.}
We evaluate on 19 genome-scale metabolic networks from the BiGG
collection~\citep{king2016bigg} and~\cite{recon2biomodels}, spanning $d=24$ (\textit{e\_coli\_core}) to
$d=4861$ (\textit{Recon3D}). Each model is reduced to full dimension as in Section~\ref{sec:background}
and rounded with \texttt{PolyRound}~\citep{PolyRound}. SB and BSB run on
the same rounded polytope $\widetilde P$ and target uniform Euclidean
surface measure on $\partial\widetilde P$. After mapping the draws back to
flux coordinates, their facet probabilities still reflect the rounded
facet areas. The dimensions and facet counts refer to the polytope seen
by the sampler.

Let $y=Tz+s$ be the full map from rounded coordinates $z$ to fluxes $y$.
On a rounded facet with unit normal $n_i$, the map scales surface area by
$\sqrt{\det H}\,w_i$, where
\[
    H=T^\top T,\qquad w_i=\sqrt{n_i^\top H^{-1}n_i}.
\]
To estimate expectations under uniform surface measure in flux coordinates,
one can reweight the draws by $w_i$. To sample that measure directly, one
can accept a proposal from facet $i$ to $j$ with probability
$\min\{1,w_j/w_i\}$ and otherwise stay at the current point.
Appendix~\ref{app:rounding} derives the area factor and proves
convergence of the corrected chain from every regular starting point.
The main SB--BSB comparison uses the rounded target throughout.
In separate runs on five metabolic models, the correction reduced minimum
ESS per second by factors of $2.4$--$2.5$ on two models and $64$--$102$ on
the other three.
We also test cubes, simplices, and Birkhoff polytopes, with BSB reflection
cap $r^\ast\in\{0.5d,0.75d,d\}$ and $L=1$. There are five instances
per family, reaching dimension $2500$. For the $n\times n$ Birkhoff
polytope, the actual dimension is $(n-1)^2$; Table~\ref{tab:full_comparison}
reports this value rather than the requested target dimension.

\paragraph{Stopping rule.}
We check $\mathrm{minESS}\ge1000$~\citep{geyer92} and
$\max\hat R<1.1$~\citep{Gelman92,vats2020revisiting} after batches of $5000$
draws ($10\,000$ for the Recon models and larger synthetic instances).
Each run uses one continued chain, initialized at the first boundary hit
of a uniformly directed ray from a feasible interior point. We discard
no burn-in and store draws in single precision. We report the minimum
coordinate ESS and the maximum $\hat R$ obtained by splitting the chain
in two without rank normalization. Wall-clock limits are $1$\,h for the
other metabolic models, $3$\,h for the Recon models, and $1$ or $2$\,h for
the synthetic instances.

We distinguish $N_{\rm gen}$ generated draws from the $N$ draws in the
retained passing prefix. For the original metabolic benchmarks, we search
for a shorter passing prefix when the first passing checkpoint has
$\mathrm{minESS}>1100$. Their reported sampling times cover all
$N_{\rm gen}$ draws and include Gram setup and diagnostics inside the
sampling binding. The separate stopping checks and prefix search are
outside that timer.
\vspace{-0.5cm}

\paragraph{Configurations and baselines.}
Both samplers expose a thinning parameter $L$: $L=1$ keeps every step, $L=d$
keeps one point in $d$. SB is run at both settings and we credit it, on each
model, with whichever reaches the target faster. We compare cost to reach a
fixed sample quality --- not work per sample, which is \emph{not} matched. One
BSB step costs $\OO((r^\ast+d)m)$ amortized against $\OO(md)$ for one SB step
(Section~\ref{sec:impl}), and measured per returned sample BSB does
$3$--$20\times$ less work than SB at $L=d$, the ratio growing with $d$. The
speed-ups reported below therefore combine a per-sample cost advantage with a
decorrelation advantage; the sample counts in Table~\ref{tab:runtime_both} separate the two.
We use our own SB implementation as the baseline because it is faster than the
  only existing one. We compared it with SB in the R package
  \texttt{hitandrun}~\citep{hitandrun} on cubes, simplices and Birkhoff
  polytopes of dimension up to $200$, with the same diagnostic targets and a
  wall-clock limit of $1800$\,s. On completed cases with $d\ge100$,
  SB in \texttt{hitandrun} takes $3.2$--$5.6$ times as long as our SB
  implementation. For the more demanding geometries, a practical limit appears
  near $d=150$: the R implementation times out after $1800$\,s on the $d=144$
  Birkhoff polytope and the $d=150$ and $d=200$ simplices, while cubes meet the
  diagnostic targets through $d=200$.

\paragraph{Validation against exact facet areas.}
We ran three seeded chains of $20\,000$ draws each on a ten-dimensional
unit box and standard simplex, with a known diagonal map whose scales
range from $1$ to $1000$. Median facet total variation against the rounded
reference was $0.0142$ for the box and $0.0075$ for the simplex. Against
the original-area reference, the errors after mapping back were $0.5964$
and $0.4787$. Weighting the same draws by $w_i$ reduced these errors to
$0.0116$ and $0.0056$. In a separate experiment, the Metropolis-corrected
sampler gave original-area errors of $0.017$ and $0.013$.
Appendix~\ref{app:exact-validation} reports the reference moments and
seed-level results.

\subsection{The reflection cap}
\label{sec:budget}

\begin{figure}[h!]
  \centering
  \includegraphics[width=\ifdefined\ARXIV 0.6\textwidth\else\columnwidth\fi]{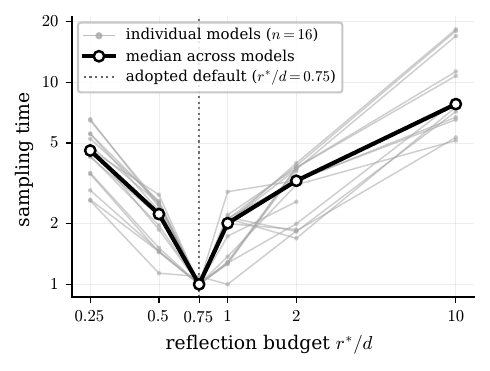}
  \caption{Relative sampling-kernel time for BSB with $L=1$, over the
  16 original metabolic models. Each model is normalized by its smallest
  successful kernel time over the tested budgets; repeated configurations
  use the fastest successful run. Thin lines show individual models and
  the heavy line shows the median over 16 models through $2d$ and 12 models at $10d$. Both axes are
  logarithmic.}
  \label{fig:budget}
\end{figure}

We sweep $r^\ast/d\in\{0.25,0.5,0.75,1,2,10\}$ on the
16-model set. Figure~\ref{fig:budget} shows a clear cost minimum near
$0.75d$, which is the fastest tested budget on 15 of the
16 models. The median normalized kernel times are approximately
$4.6$, $2.2$, $1.0$, $2.0$, $3.3$, and $7.8$, respectively.
Smaller budgets require more samples to reach the ESS target; larger
budgets increase the work per sample without a proportional reduction in
the number generated. We therefore adopt $0.75d$ for the
metabolic comparison. This is an empirical choice on the tested grid,
not a universal optimum. All 16 models have successful measurements through $2d$. The median at
$10d$ uses the 12 models with completed runs. At $0.75d$, the selected runs
generated $10\,000$ draws on 15 models and $15\,000$ on one. At $d$, they
generated $10\,000$ on 14 models and $5000$ on two.

\paragraph{Reflection-budget controls.}
Across 30 fixed-length runs on five metabolic polytopes, the exponential
budget and a mixture of uniform budgets matched in expected additional
reflections differed by $1.7$--$6.8\%$ in median minimum ESS per native
sampling second, relative to the exponential medians. In separate
stopping-rule controls, the tested $0.75d$ setting reduced median
sampler-call time from $1.248$ to $0.074$\,s on \textit{e\_coli\_core}
compared with zero additional reflections. On \textit{iLJ478}, the
number of passing trials increased from zero to three out of three.
Appendix~\ref{app:budget-controls} gives the matched design and the
comparisons with SB at $L=1$ and $L=d$.

\subsection{Metabolic-network polytopes}
\label{sec:results}

BSB reaches the diagnostic target on all 19 recorded models. SB reaches it
on nine; among its successful tested settings, $L=d$ has the
lowest kernel time on each of these models.
Table~\ref{tab:runtime_both} compares those successful configurations with
the adopted BSB setting. BSB is faster on every model, with sampling-time
speed-ups from $9.5\times$ on \textit{e\_coli\_core} to $458.9\times$ on
\textit{iJR904}. The retained prefixes also decrease: on \textit{iJR904},
SB retains $210\,000$ samples and BSB $8750$ to meet the same target.
The gain therefore combines computational cost and statistical efficiency.
The corresponding wall-clock ratios are smaller, ranging from about
$1.3\times$ to $274.1\times$.

\begin{table*}[h!]
\centering\footnotesize
\caption{Metabolic models on which both samplers reach the diagnostic target. SB uses $L=d$; BSB uses $L=1$ and $r^\ast=\operatorname{round}(0.75d)$. Times are sampling-kernel seconds; $N$ is the retained passing prefix. Repeated configurations are represented by the fastest successful kernel time.}
\label{tab:runtime_both}
\begin{tabular}{lrrrrrrr}
\toprule
& & & \multicolumn{2}{c}{Shake-and-Bake} & \multicolumn{2}{c}{BSB} & \\
\cmidrule(lr){4-5}\cmidrule(lr){6-7}
Model & $d$ & $m$ & Time (s) & $N$ & Time (s) & $N$ & Speed-up \\
\midrule
\textit{e\_coli\_core} & 24 & 36 & 0.433 & 18\,750 & 0.046 & 6\,875 & $9.5\times$ \\
\textit{iLJ478} & 59 & 96 & 7.053 & 40\,000 & 0.236 & 8\,125 & $29.9\times$ \\
\textit{iSB619} & 83 & 112 & 26.814 & 70\,000 & 0.455 & 9\,375 & $58.9\times$ \\
\textit{iHN637} & 88 & 121 & 28.849 & 65\,000 & 0.515 & 10\,000 & $56.0\times$ \\
\textit{iJN678} & 92 & 124 & 36.735 & 72\,500 & 0.527 & 7\,500 & $69.7\times$ \\
\textit{iNF517} & 106 & 199 & 69.953 & 85\,000 & 0.825 & 6\,875 & $84.8\times$ \\
\textit{iJN746} & 122 & 224 & 113.185 & 95\,000 & 0.991 & 8\,125 & $114.2\times$ \\
\textit{iAB\_RBC\_283} & 130 & 188 & 145.148 & 110\,000 & 1.032 & 8\,125 & $140.7\times$ \\
\textit{iJR904} & 232 & 291 & 1\,196.955 & 210\,000 & 2.608 & 8\,750 & $458.9\times$ \\
\bottomrule
\end{tabular}
\end{table*}

For the other ten models, no recorded SB configuration meets the target.
Table~\ref{tab:runtime_sb_fail} reports BSB's measured time, retained prefix,
and $\mathrm{minESS}/t_{\rm samp}$; we assign no finite time-to-target
speed-up to an unsuccessful SB run. The seven non-Recon models require
$6.55$--$36.92$\,s of BSB kernel time and at most about $41$\,s of total
wall-clock time. The Recon costs are substantially larger: kernel times
are $76.77$, $2283.53$, and $7422.91$\,s for \textit{Recon1},
\textit{Recon2}, and \textit{Recon3D}, respectively; all three BSB
runs remain within their 3\,h wall-clock limits.

Both \textit{Recon2} and \textit{Recon3D} retain a passing prefix of
$11\,250$ samples after generating $20\,000$. Their lower ESS rates
therefore accompany much higher generation costs, without a comparable
increase in the retained sample count. Because kernel time covers the
entire generated batch, these rates describe the recorded stopping
procedure and its batch sizes; they are not steady-state throughput
estimates for a hypothetical shorter run.

\begin{table}[h!]
\centering\footnotesize
\setlength{\tabcolsep}{3pt}
\caption{Additional metabolic models on which BSB reaches the target and no recorded SB configuration does. BSB uses the adopted configuration. Time is sampling-kernel time; $N$ is the retained passing prefix; ESS rate is $\mathrm{minESS}/t_{\rm samp}$.}
\label{tab:runtime_sb_fail}
\begin{tabular}{lrrrr}
\toprule
Model & $d$ & Time (s) & $N$ & ESS\,s$^{-1}$ \\
\midrule
\textit{iAT\_PLT\_636} & 289 & 6.554 & 9\,375 & 165.30 \\
\textit{iSDY\_1059} & 509 & 15.575 & 8\,125 & 67.09 \\
\textit{iAF1260} & 524 & 16.079 & 8\,125 & 63.79 \\
\textit{iEC1344\_C} & 578 & 21.275 & 8\,750 & 51.17 \\
\textit{iJO1366} & 582 & 23.403 & 9\,375 & 44.35 \\
\textit{iBWG\_1329} & 613 & 24.955 & 8\,750 & 42.94 \\
\textit{iML1515} & 635 & 36.916 & 11\,250 & 27.66 \\
\midrule
\textit{Recon1} & 931 & 76.769 & 8\,311 & 13.97 \\
\textit{Recon2} & 2\,764 & 2\,283.527 & 11\,250 & 0.4573 \\
\textit{Recon3D} & 4\,861 & 7\,422.907 & 11\,250 & 0.1368 \\
\bottomrule
\end{tabular}
\end{table}

\paragraph{Steps per effective sample.}
\label{sec:essrate}

\begin{figure}[h!]
  \centering
  \includegraphics[width=\ifdefined\ARXIV 0.55\textwidth\else 0.9\columnwidth\fi]{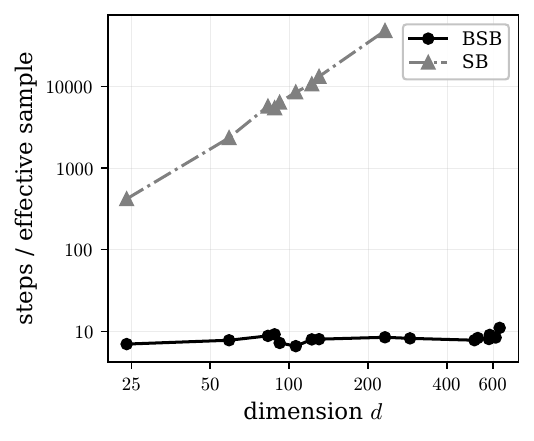}
  \caption{Markov transitions per unit of estimated ESS on the
  16 original metabolic models, with both axes logarithmic.
  The ordinate is $N L/\mathrm{minESS}$, using the recorded walk length
  $L$ and the same diagnosed prefix for $N$ and minESS. SB uses
  $L=d$; BSB uses $L=1$ and the adopted reflection budget.
  Repeated successful measurements are averaged within each model and
  configuration. Only successful runs are shown: nine models for SB and
  16 for BSB. The horizontal axis uses the corrected model dimensions.}
  \label{fig:essrate}
\end{figure}

Figure~\ref{fig:essrate} separates the number of underlying chain
transitions from their runtime cost. BSB requires approximately
$6.6$--$11.0$ transitions per unit of minESS over the dimension
range $24$--$635$. SB requires approximately $419$--$48\,222$, over its
nine successful models with dimensions up to $232$.
The factor $L$ is essential: SB's retained samples are thinned, so counting
only $N$ would omit the intervening transitions.

One BSB transition includes multiple billiard segments, whereas an SB
transition uses one chord. The ordinate therefore measures transition
efficiency rather than equal computational work. These measurements depend
on both geometry and rounding, and the benchmark does not establish an
asymptotic mixing rate. We fit no scaling exponent.

\subsection{Synthetic benchmarks}
\label{sec:synthetic}
\vspace{-0.2cm}
BSB reaches the target on all 15 instances. Table~\ref{tab:full_comparison}
selects the successful cap with the smallest kernel time for each one and appears in Appendix~\ref{app:synthetic-scaling}.
The fastest cap is $0.5d$ for every cube and $d$ for every Birkhoff
instance; simplices favor $d$ except at $d=2000$, where $0.75d$ is fastest.
The selected passing prefixes contain about $4500$--$5000$ points for cubes,
$8100$--$16\,300$ for simplices, and $8600$--$9400$ for Birkhoff polytopes.
None of the 11 recorded SB runs, all using $L=d$, reaches the target.
On the smallest instances, SB attains minESS values of $189.3$ for the
cube, $29.9$ for the simplex, and $17.2$ for the dimension-$484$ Birkhoff
polytope. The recorded larger SB runs time out before a diagnostic
checkpoint is available. Missing SB configurations are not counted as
failures.

\section{Conclusion and limitations}
\label{sec:conclusion}

Billiard Shake-and-Bake replaces the single chord of Running Shake-and-Bake with
  a billiard trajectory whose number of reflections is drawn independently of the
  current point. The chain converges in total variation to the uniform boundary
  measure from every regular starting point, and in practice it reaches the
  target $\mathrm{minESS}\ge1000$, $\max\hat R<1.1$ on all 19 metabolic polytopes
  we tested, up to Recon3D at $d=4861$, while Shake-and-Bake reaches it on 9 of
  16 and is $9.5$--$459\times$ slower where both succeed.
 
  The work has clear limits. Theorem~\ref{thm:main} is asymptotic: it gives no
  explicit mixing-time bound, so the default $r^\ast=0.75d$ rests on the sweep of
  Section~\ref{sec:budget} rather than on theory. The experiments use single runs,
  depend on the rounding applied before sampling, and exercise only the dense
  code path. Natural next steps are an explicit rate for BSB or for 
  Shake-and-Bake itself, sparse polytopes, and using boundary samples to study
  the effect of gene deletions on metabolic models.

\subsection*{Acknowledgments}
Iva Janković was supported by the United Kingdom Research and Innovation (grant EP/Y030869/1), UKRI AI Centre for Doctoral Training in Biomedical Innovation at the University of Edinburgh. This work was also supported in part by a Google Summer of Code 2025 project \textit{Shake and Bake - Sampling from the boundary of convex polytopes} with the GeomScale organization. Additionally, we thank Prof. Diego A. Oyarzún  for bringing this problem to our attention.

\subsection*{AI use statement}

In this work, we used generative AI tools for review and proofread the text of this paper as well as for generating code for experiments and plots. We have also used generative AI tools to check the correctness of our proofs.
We have not used generative AI tools for generating code that implements the core algorithms and methods of this paper neither for solving research questions or writing proofs for theorems.
We have reviewed and checked all AI-assisted work.
We take responsibility for the final content of this work, including text, claims, or artifacts produced with the aid of generative AI.

\bibliography{refs}

\clearpage
\appendix

\section{Proof of Theorem~\ref{thm:main}}
\label{app:proof}

\subsection*{Setting and notation}

\begin{restated}{assumption}{ass:P}
\AssPStatement
\end{restated}

A constraint $i$ is \emph{active} at $x\in P$ if $a_i^\top x=b_i$. The
\emph{skeleton} $\skel:=\bigcup_{i\neq j}F_i\cap F_j$ is the set of boundary
points at which at least two constraints are active. Each $F_i\cap F_j$ is a
polytope of dimension at most $d-2$, so
\begin{equation}\label{eq:skel-small}
\Hs{d-1}(\skel)=0,
\qquad
\Hs{d-2}(\skel)<\infty .
\end{equation}
The \emph{regular boundary} is $\reg:=\bdP\setminus\skel=\bigcup_i\relint F_i$.
At $x\in\reg$ exactly one constraint is active. We write $F(x)$ for its index,
so that $x\in\relint F_{F(x)}$, and $n_x:=a_{F(x)}$ for the unit \emph{outward}
normal at $x$. The inward hemisphere of directions at $x$ is
$\Hem{x}:=\{v\in\Sph:\ n_x^\top v<0\}$. We write
$\meas:=\Hs{d-1}(\,\cdot\,\cap\bdP)$ for the surface measure,
$|\bdP|:=\meas(\bdP)\in(0,\infty)$, and $\sigma:=\meas/|\bdP|$ for the
normalized (uniform) boundary measure; note that $\sigma(\skel)=0$. On $\Sph$,
$\Hs{d-1}$ is spherical measure, and $\kappa_{d-1}$ is the volume of the unit
ball of $\R^{d-1}$. The total variation distance is
$\|\mu-\nu\|_{\TV}:=\sup_B|\mu(B)-\nu(B)|$ over Borel sets $B$. For a measure
$\mu$, a set $N$ is \emph{$\mu$-null} if $\mu(N)=0$, and a property holds
\emph{$\mu$-almost everywhere} ($\mu$-a.e.) if it fails only on a $\mu$-null
set. For a probability measure we also say \emph{almost surely}.

We refer to the three parts of Algorithm~\ref{alg:bsb} as the \emph{budget},
\emph{direction} and \emph{trajectory} steps. The draws $(z,U,u)$ are
independent of one another and of the past. In particular the law of $r$ does
not depend on the current state, and the chain is $X_{n+1}:=x'(X_n)$ with fresh
randomness at each step. We use two conventions throughout. First, the minimum
in the trajectory step is over a nonempty set, since a direction with
$a_i^\top v\le0$ for all $i$ would lie in the recession cone of $P$, which is
$\{0\}$ because $P$ is bounded. Second, on the null event that some hit has
more than one active constraint, the step stops and outputs $x':=x$, so $x'$ is
defined for every draw.

In Theorem~\ref{thm:main}, $K$ is the transition kernel of
Corollary~\ref{cor:chain}, and $K^n(x,\cdot)$ is the law of $X_n$ when
$X_0=x$.

\subsection*{The reflection budget and the direction law}

\begin{lemma}[Reflection-budget law]\label{lem:budget}
Let $p_k:=\Pr(r=k)$. Then $p_0>0$, $p_k>0$ for $1\le k\le r^\ast-2$, and
$p_k=0$ otherwise; in particular $r\in\{0,\dots,r^\ast-1\}$ almost surely.
\end{lemma}

\begin{proof}
Let $s:=\lfloor(1-z)\,r^\ast\rfloor$, so $r=\max(s-1,0)$. Now $s=k$ if and only if
$z\in\big(1-\tfrac{k+1}{r^\ast},\,1-\tfrac{k}{r^\ast}\big]$, so
$q_k:=\Pr(s=k)=e^{-\lambda}\big(e^{\lambda(k+1)/r^\ast}-e^{\lambda k/r^\ast}\big)/(1-e^{-\lambda})>0$
for $0\le k<r^\ast$, while $s=r^\ast$ forces $z=0$, a null event. Hence
$p_0=q_0+q_1$ (with $q_1:=0$ if $r^\ast=1$), $p_k=q_{k+1}$ for
$1\le k\le r^\ast-2$, and $p_k=0$ otherwise.
\end{proof}

Only three properties of the budget law are used below: $r<r^\ast$ almost
surely, $p_0>0$ (Proposition~\ref{prop:twostep}), and the independence of the
weights $p_k$ from the current state (Corollary~\ref{cor:reversible}).

\begin{lemma}[Direction law]\label{lem:direction}
For $x\in\reg$, the direction $v$ drawn in the direction step has density
$f_x(v)=|n_x^\top v|/\kappa_{d-1}$ on $\Hem{x}$ with respect to spherical
measure. This is the cosine law of Running Shake-and-Bake
\citep{Boender91,romeijn1991}, and its normalizing constant $\kappa_{d-1}$ does
not depend on the facet.
\end{lemma}

\begin{proof}
Since $\Pr(\rho\le s)=s^{d-1}$, $w:=\rho u$ is uniform on the unit ball of
$n_x^\perp$, and $v$ is its lift $w-\sqrt{1-\|w\|^2}\,n_x$ to $\Hem{x}$. The
orthogonal projection of $\Hem{x}$ onto that ball has Jacobian $|n_x^\top v|$,
and the change-of-variables formula
\citep[Section~3.3.3, Theorem~2]{evans_gariepy} gives the density.
\end{proof}

\subsection*{Billiard trajectories: unfolding and almost-sure regularity}

\begin{definition}[Regular trajectory]\label{def:regular}
Fix $x\in\reg$, $v\in\Hem{x}$ and an integer $r\ge0$, and run the trajectory
step from $x_0:=x$, $v_0:=v$. The resulting data
$(x_0,v_0),(x_1,v_1),\dots,(x_r,v_r),x_{r+1}$ form the \emph{trajectory} with
$r$ reflections. The points $x_1,\dots,x_{r+1}$ are its \emph{hits} and
$\ell_1,\dots,\ell_{r+1}$ its segment lengths. The trajectory is
\emph{regular} if every hit lies in $\reg$, i.e.\ exactly one constraint is
active at each $x_k$. We then denote that constraint's index by $j_k$, so
that $x_k\in\relint F_{j_k}$.
\end{definition}

\begin{lemma}[Hits exist and are strict crossings]\label{lem:strict}
Let $x_{k-1}\in\reg$ and $v_{k-1}\in\Sph$ with
$a_{F(x_{k-1})}^\top v_{k-1}<0$. Then:
\begin{enumerate}
\item[(i)] $\{t\ge0:\ x_{k-1}+t\,v_{k-1}\in P\}=[0,\ell_k]$ with
$0<\ell_k<\infty$, the open segment $\{x_{k-1}+t v_{k-1}:0<t<\ell_k\}$ lies in
$\interior P$, and $x_k:=x_{k-1}+\ell_k v_{k-1}\in\bdP$;
\item[(ii)] every constraint $i$ active at $x_k$ satisfies
$a_i^\top v_{k-1}>0$. In particular, if $x_k$ is a regular hit, then
$a_{j_k}^\top v_{k-1}>0$ and, after the reflection,
$a_{j_k}^\top v_k=-a_{j_k}^\top v_{k-1}<0$, so the lemma applies to the next
segment as well.
\end{enumerate}
\end{lemma}

\begin{proof}
Only $F(x_{k-1})$ is active at $x_{k-1}$, and it becomes slack along the ray,
so the ray enters $\interior P$; boundedness and convexity give $[0,\ell_k]$.
A constraint active at some $t_0\in(0,\ell_k)$ would be an affine function of
$t$ attaining its maximum at an interior point, hence constant and active at
$t=0$, which is impossible. This gives (i), and (ii) follows because an active
constraint at $x_k$ increases to $b_i$ along the segment.
\end{proof}

Hence, from a regular point in an inward direction, hits always exist and are
transversal, and the only possible degeneracy is a hit on $\skel$. We use the
classical unfolding of billiard trajectories \citep{tabachnikov1995}. For
$j\in\{1,\dots,m\}$ let $R_j(u):=u-2(a_j^\top u-b_j)\,a_j$ be the affine
reflection in $H_j$, and $R_j'(u):=u-2(a_j^\top u)\,a_j$ its linear part.

\begin{proposition}[Unfolding]\label{prop:unfold}
Let $x\in\reg$, $v\in\Hem{x}$ and $r\ge0$, and suppose that the first $r$ hits
$x_1,\dots,x_r$ of the trajectory from $(x,v)$ are regular, with hit facets
$j_1,\dots,j_r$. By Lemma~\ref{lem:strict} the next hit $x_{r+1}$ then exists;
its regularity is not assumed. Define the isometries $T_0:=\mathrm{id}$ and
$T_k:=T_{k-1}\circ R_{j_k}$ for $1\le k\le r$, with linear (orthogonal) parts
$O_k$. Note that $T_k$ depends only on $(j_1,\dots,j_k)$. Then for
$0\le k\le r$:
\begin{enumerate}
\item[(i)] $O_k\,v_k=v$;
\item[(ii)] $T_k(x_{k+1})=x+(\ell_1+\dots+\ell_{k+1})\,v$. In particular the
\emph{unfolded} hits lie on the ray $\{x+tv:t>0\}$, and
$\|T_r(x_{r+1})-x\|=\ell_1+\dots+\ell_{r+1}$;
\item[(iii)] for $k<r$, and also for $k=r$ whenever $x_{r+1}$ is regular with
facet $j_{r+1}$, $T_k(H_{j_{k+1}})$ is the affine hyperplane with unit normal
$\tilde n_{k+1}:=O_k\,a_{j_{k+1}}$, and
$\tilde n_{k+1}^\top v=a_{j_{k+1}}^\top v_k>0$.
\end{enumerate}
\end{proposition}

\begin{proof}
Induction on $k$, using that $R_{j_k}$ fixes $x_k\in H_{j_k}$, that $R_{j_k}'$ is
an involution with $v_k=R_{j_k}'(v_{k-1})$, and, for (iii), that $O_k$ preserves
inner products together with Lemma~\ref{lem:strict}(ii).
\end{proof}

\begin{proposition}[Almost-sure regularity]\label{prop:regular}
Let $x\in\reg$ and $r\ge0$. For $\Hs{d-1}$-a.e.\ $v\in\Hem{x}$, and hence almost
surely for the direction drawn with density $f_x$, the trajectory from $(x,v)$ with $r$ reflections is regular.
\end{proposition}

\begin{proof}
Suppose the first $k-1$ hits are regular, with facets $j_1,\dots,j_{k-1}$. By
Proposition~\ref{prop:unfold}(ii), $x_k\in\skel$ implies $x+tv\in T_{k-1}(\skel)$
for some $t>0$, i.e.\ $v$ lies in the radial projection from $x$ of
$T_{k-1}(\skel)$. This set has finite $\Hs{d-2}$ measure by~\eqref{eq:skel-small},
since $T_{k-1}$ is an isometry. Off each ball $B_{1/n}(x)$ the radial projection
is Lipschitz, so the image has finite $\Hs{d-2}$ measure and is therefore
$\Hs{d-1}$-null \citep[Sections~2.1, 2.4.1 and~3.1.1]{evans_gariepy}. There are
at most $m^{k-1}$ possible maps $T_{k-1}$, and induction on $k\le r+1$
concludes.
\end{proof}

\begin{corollary}[The BSB step is well defined on $\reg$]\label{cor:chain}
For every $x\in\reg$ the BSB step is almost surely well defined (all hits
regular, all minimizers in the trajectory step unique) and $x'\in\reg$.
Consequently the transition kernels
\[
K_r(x,\cdot):=\Pr\big(x'\in\cdot\;\big|\;\text{budget}=r\big),
\qquad
K(x,\cdot):=\sum_{k=0}^{r^\ast-1}p_k\,K_k(x,\cdot)
\]
are probability measures on $\reg$.
\end{corollary}

\begin{proof}
This is Proposition~\ref{prop:regular} together with Lemma~\ref{lem:budget}.
\end{proof}

\subsection*{Transition densities and reversibility}

Throughout this part fix $r\in\{0,\dots,r^\ast-1\}$ and $x\in\reg$. A
\emph{word} is a tuple $\word=(j_1,\dots,j_r;\,j_{r+1})$ of facet indices:
the reflection facets, then the landing facet. Let
\[
D_\word(x):=\{v\in\Hem{x}:\ \text{the trajectory from }(x,v)\text{ with }r
\text{ reflections is regular with hit facets }\word\}.
\]
By Proposition~\ref{prop:regular} the sets $\{D_\word(x)\}_\word$ partition
$\Hem{x}$ up to a null set. For $v\in D_\word(x)$ write
$y(v):=x_{r+1}(v)\in\relint F_{j_{r+1}}$ for the endpoint. Put $T_\word:=T_r$,
which is constant on $D_\word(x)$, and $\tilde n_\word:=O_r\,a_{j_{r+1}}$. Then
Proposition~\ref{prop:unfold} gives, on $D_\word(x)$,
\begin{equation}\label{eq:endpoint}
T_\word\big(y(v)\big)=x+L(v)\,v,\qquad
L(v)=\ell_1+\dots+\ell_{r+1},\qquad
\tilde n_\word^\top v>0 .
\end{equation}

\begin{proposition}[Fixed-word transition density]\label{prop:wdensity}
For every word $\word$ and Borel $B\subseteq\bdP$,
\[
K_{r,\word}(x,B):=\Pr\big(v\in D_\word(x),\ y(v)\in B\big)
=\int_B k_{r,\word}(x,y)\,\meas(dy).
\]
Here $E_\word(x):=y\big(D_\word(x)\big)$, and for $y\in E_\word(x)$ there is a
unique regular $\word$-trajectory from $x$ to $y$. Writing $v_0$ and $v_r$ for
its initial and final directions and $L_\word(x,y)$ for its total length,
\begin{equation}\label{eq:kformula}
k_{r,\word}(x,y)=
\frac{\big|n_x^\top v_0\big|\;\big|n_y^\top v_r\big|}
     {\kappa_{d-1}\;L_\word(x,y)^{\,d-1}}\;
\mathbf 1\big[y\in E_\word(x)\big].
\end{equation}
Consequently $K_r(x,\cdot)$ and $K(x,\cdot)$ have densities
$k_r(x,\cdot):=\sum_\word k_{r,\word}(x,\cdot)$ and
$k(x,\cdot):=\sum_{r<r^\ast}p_r\,k_r(x,\cdot)$ with respect to $\meas$. In
particular $K(x,\cdot)\ll\sigma$ for every $x\in\reg$.
\end{proposition}

\begin{proof}
Let $\tilde H:=T_\word(H_{j_{r+1}})$. By~\eqref{eq:endpoint}, for
$v\in D_\word(x)$ the unfolded endpoint $z:=T_\word(y(v))$ is the point where
the ray from $x$ in direction $v$ meets $\tilde H$, and $\tilde n_\word^\top v>0$.
A ray meets a hyperplane at most once, so $v\mapsto y(v)$ is injective on
$D_\word(x)$, which gives uniqueness. The change of variables from the
direction $v$ to the hit point $z$ on $\tilde H$ is the solid-angle formula
$\Hs{d-1}(dv)=\tilde n_\word^\top v\,\|z-x\|^{-(d-1)}\,\Hs{d-1}(dz)$
(\citealp[proof of Lemma~3.2(i) and Fig.~4]{Comets09billiards};
\citealp[Section~3.3.3, Theorem~2]{evans_gariepy}). The isometry $T_\word^{-1}$
carries $\Hs{d-1}$ on $\tilde H$ to $\Hs{d-1}$ on $H_{j_{r+1}}$, which agrees
with $\meas$ on $F_{j_{r+1}}$. Combining this with $f_x$ from
Lemma~\ref{lem:direction}, and using $\|z-x\|=L_\word(x,y)$ and
$\tilde n_\word^\top v=a_{j_{r+1}}^\top v_r=|n_y^\top v_r|$
(Proposition~\ref{prop:unfold}(ii),(iii)), gives~\eqref{eq:kformula}. For fixed
$r$ there are finitely many words, and they exhaust the step up to a null event
by Proposition~\ref{prop:regular}.
\end{proof}

The trajectory data are finite compositions of explicit Borel operations in
$(x,v)$, so $D_\word(x)$ is Borel, $k_{r,\word}$, $k_r$ and $k$ are jointly
Borel on $\reg\times\bdP$, and $K_r$ and $K$ are Markov kernels. (For the set
$\{(x,y):y\in E_\word(x)\}$, note that $y\in E_\word(x)$ if and only if
$y\in H_{j_{r+1}}$ and $(T_\word(y)-x)/\|T_\word(y)-x\|\in D_\word(x)$. The
restriction to the landing hyperplane is needed, since the reflection point
$x_r$ satisfies the second condition as well.) Realizing the chain by
$X_{n+1}:=x'(X_n,\xi_{n+1})$ with i.i.d.\ driving variables
\citep[Theorem~3.4.1]{meyn_tweedie}, Corollary~\ref{cor:chain} and induction on
$n$ show that $X_n\in\reg$ and that step $n+1$ is regular, almost surely for
every $n$.

\begin{proposition}[Symmetry of the fixed-budget density]\label{prop:sym}
For all $x,y\in\reg$ and all $r<r^\ast$, $k_r(x,y)=k_r(y,x)$.
\end{proposition}

\begin{proof}
Billiard trajectories are reversible. If the $\word$-trajectory from $x$ to $y$
has hits $x_1,\dots,x_r$ and directions $v_0,\dots,v_r$, then the trajectory
from $y$ in direction $-v_r\in\Hem{y}$ meets $\bdP$ successively at
$x_r,\dots,x_1,x$, because each segment's interior lies in $\interior P$
(Lemma~\ref{lem:strict}). Since $R_j'$ is a linear involution, it leaves $x_k$
in direction $-v_{k-1}$. It is therefore regular, with word
$\word^-:=(j_r,\dots,j_1;\,F(x))$, directions $-v_r,\dots,-v_0$ and the same
length. Hence $y\in E_\word(x)$ if and only if $x\in E_{\word^-}(y)$, and
by~\eqref{eq:kformula}
\[
k_{r,\word^-}(y,x)
=\frac{|n_y^\top v_r|\,|n_x^\top v_0|}
      {\kappa_{d-1}\,L_\word(x,y)^{d-1}}\,
 \mathbf 1\big[x\in E_{\word^-}(y)\big]
=k_{r,\word}(x,y).
\]
Only words landing on $F(y)$ contribute to $k_r(x,y)$, and only words landing on
$F(x)$ contribute to $k_r(y,x)$. Since $\word\mapsto\word^-$ is a bijection
between these two sets of words, summing gives $k_r(x,y)=k_r(y,x)$.
\end{proof}

\begin{corollary}[Reversibility and stationarity]\label{cor:reversible}
$K$ satisfies detailed balance with respect to $\sigma$,
$\sigma(dx)\,K(x,dy)=\sigma(dy)\,K(y,dx)$, and $\sigma$ is stationary for $K$.
\end{corollary}

\begin{proof}
The weights $p_r$ do not depend on the state, so by
Proposition~\ref{prop:sym} the jointly Borel density $k=\sum_rp_rk_r$ is
symmetric on $\reg\times\reg$, whose complement is
$\meas\otimes\meas$-null. Both sides of the detailed-balance identity therefore
equal $|\bdP|^{-1}k(x,y)\,\meas(dx)\,\meas(dy)$. Detailed balance implies
stationarity \citep[Proposition~1]{roberts_rosenthal2004}.
\end{proof}

For $r=0$ the only word is the landing facet and $T_\word=\mathrm{id}$, so
\eqref{eq:kformula} reduces to the Running Shake-and-Bake transition density
$k_0(x,y)=|n_x^\top(y-x)|\,|n_y^\top(y-x)|\,/\,(\kappa_{d-1}\|y-x\|^{d+1})$ for
$y\in E_{(F(y))}(x)$ \citep{romeijn1991}; see also
\citet[eq.~(3)--(4)]{Comets09billiards}. BSB with $r^\ast=1$ is Running
Shake-and-Bake, and Proposition~\ref{prop:sym} extends its symmetry to any
reflection budget.

\subsection*{Positivity, irreducibility, aperiodicity}

\begin{lemma}[Chord positivity]\label{lem:chord}
Let $x,y\in\reg$ lie on distinct facets. Then the open segment $(x,y)$ lies in
$\interior P$ and $k_0(x,y)>0$.
\end{lemma}

\begin{proof}
Suppose $u=(1-t)x+ty\in\bdP$ for some $t\in(0,1)$, and let $i$ be active at
$u$. From $a_i^\top x\le b_i$, $a_i^\top y\le b_i$ and
$(1-t)a_i^\top x+t\,a_i^\top y=b_i$ we get $a_i^\top x=a_i^\top y=b_i$. So $i$
is active at both $x$ and $y$, and regularity forces $i=F(x)=F(y)$,
contradicting distinct facets. Hence $(x,y)\subset\interior P$. Moreover
$a_{F(x)}^\top y<b_{F(x)}$, since equality would make $F(x)$ a second active
constraint at the regular point $y$; symmetrically,
$a_{F(y)}^\top x<b_{F(y)}$. Thus $v:=(y-x)/\|y-x\|\in\Hem{x}$, the trajectory
from $(x,v)$ with $0$ reflections has its first hit at $y$
(Lemma~\ref{lem:strict}(i)), and this hit is regular. So
$y\in E_{(F(y))}(x)$, and~\eqref{eq:kformula} gives $k_0(x,y)>0$.
\end{proof}

Conversely, $k_0(x,y)=0$ whenever $F(x)=F(y)$, since a chord cannot leave a
facet and land on the same facet. The density is therefore not everywhere
positive, and the classical argument of
\citet[Theorem~2]{smith1984efficient}, which assumes a positive density, does
not apply. We use the two-step kernel instead, much as
\citet[Theorem~2]{Gryazina14} use the $N$-step density of the Billiard Walk in
nonconvex domains.

\begin{proposition}[Two-step positivity and $\sigma$-irreducibility]
\label{prop:twostep}
For every $x\in\reg$ and every Borel $B\subseteq\bdP$ with $\sigma(B)>0$,
$K^2(x,B)>0$. In particular, the BSB chain on $\reg$ is $\sigma$-irreducible.
\end{proposition}

\begin{proof}
Since $\sigma(\skel)=0$, we have $\sigma(B)=\sum_i\sigma(B\cap\relint F_i)$, so
we can fix $i$ with $\sigma(B\cap\relint F_i)>0$. Choose $j\notin\{F(x),i\}$,
which is possible because $m\ge3$ (Assumption~\ref{ass:P}). As kernels,
$K\ge p_0K_0$ with $p_0>0$ (Lemma~\ref{lem:budget}), so
\[
K^2(x,B)\;\ge\;p_0^2\int_{\relint F_j}K_0(z,B)\,K_0(x,dz).
\]
For every $z\in\relint F_j$,
$K_0(z,B)\ge\int_{B\cap\relint F_i}k_0(z,y)\,\meas(dy)>0$, because the
integrand is strictly positive by Lemma~\ref{lem:chord} (as $i\neq j$) and the
domain has positive measure. Likewise
$K_0(x,\relint F_j)=\int_{\relint F_j}k_0(x,z)\,\meas(dz)>0$, since
$j\neq F(x)$. The integral of a strictly positive measurable function over a
set of positive $K_0(x,\cdot)$-measure is strictly positive, which proves the
claim.
\end{proof}

Following \citet{tierney1994}, we call the chain \emph{periodic} if there are
$d'\ge2$ and \emph{nonempty} disjoint Borel sets
$X_1,\dots,X_{d'}\subseteq\reg$ with $K(x,X_{i+1})=1$ for all $x\in X_i$
($1\le i\le d'-1$) and $K(x,X_1)=1$ for all $x\in X_{d'}$; otherwise it is
\emph{aperiodic}. Since every BSB step spends its whole budget, $K(x,\cdot)$
has no atom at $x$, so aperiodicity cannot be obtained from a holding
probability and needs an argument.

\begin{proposition}[Aperiodicity]\label{prop:aperiodic}
The BSB chain is aperiodic.
\end{proposition}

\begin{proof}
Suppose that $X_1,\dots,X_{d'}$ as above exist, with $d'\ge2$, and pick
$x\in X_1$. Since $K(x,X_2)=1$ and $K(x,\cdot)\ll\sigma$
(Proposition~\ref{prop:wdensity}), we have $\sigma(X_2)>0$. Let $X_{(3)}:=X_3$
if $d'\ge3$ and $X_{(3)}:=X_1$ if $d'=2$. Then
\[
K^2(x,X_{(3)})=\int_{X_2}K(z,X_{(3)})\,K(x,dz)=K(x,X_2)=1 .
\]
In either case $X_2\cap X_{(3)}=\emptyset$, hence $K^2(x,X_2)=0$. But
$\sigma(X_2)>0$, so Proposition~\ref{prop:twostep} gives $K^2(x,X_2)>0$, a
contradiction.
\end{proof}

\subsection*{Proof of the theorem}

\begin{proof}[Proof of Theorem~\ref{thm:main}]
Part (i) is Corollary~\ref{cor:chain} together with the remark after
Proposition~\ref{prop:wdensity}, and part (ii) is
Corollary~\ref{cor:reversible}.

For (iii), $\sigma$-irreducibility and aperiodicity are
Propositions~\ref{prop:twostep} and~\ref{prop:aperiodic}. For Harris recurrence
we use \citet[Corollary~1]{tierney1994}. The state space $\reg$ is a Borel
subset of $\R^d$, so its $\sigma$-algebra is countably generated, as
\citet{tierney1994} requires. The chain is $\sigma$-irreducible with invariant
probability $\sigma$, and $K(x,\cdot)\ll\sigma$ for every $x\in\reg$
(Proposition~\ref{prop:wdensity}). The corollary then gives Harris recurrence.

For (iv), \citet[Theorem~1]{tierney1994} shows that the chain is positive
recurrent with $\sigma$ as its unique invariant distribution. With aperiodicity,
the same theorem gives $\|K^n(x,\cdot)-\sigma\|_{\TV}\to0$ for $\sigma$-almost
every $x$, and Harris recurrence extends this to every $x\in\reg$. Tierney's
total variation norm is twice ours, which does not affect the limit.

Finally, the chain is positive Harris with invariant probability $\sigma$, so
by \citet[Theorem~17.0.1(i)]{meyn_tweedie}, for every Borel $h$ with
$\sigma(|h|)<\infty$ and every starting point $x\in\reg$,
$\frac1n\sum_{i=1}^nh(X_i)\to\sigma(h)$ almost surely.
\end{proof}

\section{Surface measure under affine rounding}
\label{app:rounding}

Let $\widetilde P\subset\R^d$ denote the rounded polytope and let
$y=Tz+s$ be the full map from rounded coordinates to flux coordinates.
The matrix $T$ has full column rank and includes the null-space embedding,
scaling, and inverse rounding map. Flux-space surface area here means
$(d-1)$-dimensional Hausdorff measure on the boundary relative to the
affine hull of the feasible flux set. Let $A_i$ be the area of a facet of
$\widetilde P$, $n_i$ its unit outward normal, and $U_i$ a matrix whose
columns form an orthonormal basis of its tangent space. The area factor
on this facet is
\begin{equation}\label{eq:rounding-surface-jacobian}
    J_i = \sqrt{\det(U_i^\top H U_i)}
        = \sqrt{\det H}\,w_i,\qquad
    H=T^\top T,\qquad w_i=\sqrt{n_i^\top H^{-1}n_i}.
\end{equation}
The first equality is the Gram determinant of $TU_i$. For the second,
take the orthogonal matrix $Q_i=[U_i\;\;n_i]$. The determinant of
$U_i^\top H U_i$ is the last diagonal cofactor of $Q_i^\top H Q_i$.
By the cofactor formula, this equals $\det(H)n_i^\top H^{-1}n_i$.

The mapped draws from the rounded target have facet masses
$A_i/\sum_j A_j$. Normalized surface measure in flux coordinates has
masses $w_i A_i/\sum_j w_j A_j$. Given a facet, both measures are uniform
over its image because the area factor is constant on the facet.
Thus, the pullback of the original-area target to $\partial\widetilde P$
has density proportional to $w_i$ on facet $i$ relative to normalized
rounded surface area. In particular,
$\max_i w_i/\min_i w_i\le \sigma_{\max}(T)/\sigma_{\min}(T)$, since
$1/\sigma_{\max}(T)\le w_i\le1/\sigma_{\min}(T)$ for every unit $n_i$.

\subsection{Correction for original-coordinate surface area}
\label{app:area-correction}

Write $\sigma$ for normalized rounded surface area and let $w(z)=w_i$
on the relative interior of facet $i$. The desired probability on
$\partial\widetilde P$ is $\pi(dz)=w(z)\sigma(dz)/\sigma(w)$. For weighted
estimation, its expectations are given by
$\pi(f)=\sigma(wf)/\sigma(w)$. To generate a Markov chain targeting
$\pi$, use the reversible BSB kernel $K$ as a proposal and accept a move
from $z$ to $z'$ with probability
$\alpha(z,z')=\min\{1,w(z')/w(z)\}$. On rejection the chain stays at $z$.
Detailed balance follows because the accepted joint measure is
proportional to
$\min\{w(z),w(z')\}\sigma(dz)K(z,dz')$, which is symmetric by
Corollary~\ref{cor:reversible}. The diagonal rejection term is also
symmetric.

The corrected kernel dominates $(w_{\min}/w_{\max})K$, where
$0<w_{\min}\le w_{\max}<\infty$. Thus it preserves irreducibility and
aperiodicity, and $\pi$ is equivalent to $\sigma$. The resulting
$\pi$-almost-everywhere total variation convergence
\citep[Theorem~1]{tierney1994} extends to every regular start. Indeed,
the first acceptance occurs almost surely by the positive acceptance
bound, and its location has a density with respect to $\pi$ because the
proposal has a density with respect to $\sigma$
(Proposition~\ref{prop:wdensity}). Conditioning on this first accepted
move gives the extension. The same correction can use Running SB as the
proposal.

Table~\ref{tab:metropolis-cost} reports the measured cost of the
correction in a separate five-model comparison. Both SB and BSB in the
main metabolic benchmark use the common rounded target. For exploring
active bounds, that target can allot more draws to facets with little
original-area mass. In the scaled box of
Appendix~\ref{app:exact-validation}, each facet perpendicular to the
longest axis has $0.027\%$ of the original area and $5\%$ of the rounded
area. The map back to flux coordinates preserves feasibility and
the identities of active bounds, which is the feature relevant to
exploration in Flux Cone Learning.

\begin{table}[!htbp]
\centering\small
\setlength{\tabcolsep}{4pt}
\caption{Cost of the original-area Metropolis correction relative to plain BSB in the five-model comparison. The last column is the factor by which minimum ESS per second fell.}
\label{tab:metropolis-cost}
\begin{tabular}{rrrr}
\toprule
Models & $w_{\max}/w_{\min}$ & Acceptance & ESS/s loss factor \\
\midrule
2 & $\approx 10^3$ & $45$--$48\%$ & $2.4$--$2.5$ \\
3 & $6\times10^8$ to $6\times10^{10}$ & $\approx2\%$ & $64$--$102$ \\
\bottomrule
\end{tabular}
\end{table}

\section{Additional experiments}
\label{app:additional-experiments}

\subsection{Validation against exact facet areas}
\label{app:exact-validation}

We drew three seeded BSB chains of $20\,000$ samples for each of the
ten-dimensional unit box and standard simplex. We mapped draws to the
anisotropic shapes with $T=\operatorname{diag}(s_1,\ldots,s_d)$ and
$s_i=10^{3(i-1)/(d-1)}$. For the unit box, the $2d$ facets have equal
area and the facets normal to coordinate $i$ have weight $1/s_i$.
For the standard simplex, the $d$ coordinate facets and the sloping
facet have rounded areas in the ratio $1:\cdots:1:\sqrt d$. Their
weights are $1/s_i$ for the coordinate facets and
$\sqrt{\sum_i s_i^{-2}/d}$ for the sloping facet. Normalizing the rounded facet areas gives the rounded probabilities.
Multiplying those areas by the factors in
\eqref{eq:rounding-surface-jacobian} before normalizing gives the
original-coordinate probabilities.

For each chain we report the total variation distance on facet labels,
$\tfrac12\sum_i|\hat p_i-p_i|$, where $p_i$ is the exact area fraction.
We also compare moments in the mapped coordinates. For the box, with
$p_d^+$ and $p_d^-$ the masses of the two facets normal to the last
axis, the exact moment is
$\mathbb E[Y_d^2]=s_d^2\{p_d^++(1-p_d^+-p_d^-)/3\}$. For the simplex
it is $\mathbb E[Y_d]=s_d(1-p_d^0)/d$, where $p_d^0$ is the mass of the
facet $Y_d=0$. Using rounded or original masses in these formulas
gives the two references in Table~\ref{tab:seeded-exact-moments}.

Table~\ref{tab:seeded-facet-validation} includes the maximum gauge
Kolmogorov--Smirnov statistic over the three most visited facets in
each run. The gauge is radial distance from a fixed relative-interior
point of the facet, divided by the distance from that point to the
facet boundary along the same ray. The reference cumulative distribution
for a uniform draw on the facet is $u^{d-1}$ for $u\in[0,1]$.
We report the statistic descriptively because draws are autocorrelated.
Kish ESS, $(\sum_\ell w_\ell)^2/\sum_\ell w_\ell^2$, measures weight
concentration. These tests use a fixed draw count.

\begin{table}[!htbp]
\centering\small
\setlength{\tabcolsep}{4pt}
\caption{Seeded validation on the ten-dimensional box and simplex with $20\,000$ draws per chain. The three TV columns use, respectively, the rounded target, the original-area target after mapping back, and the original-area target after weighting by $w_i$. Gauge $D$ is the largest statistic on the three most visited facets.}
\label{tab:seeded-facet-validation}
\begin{tabular}{lrrrrrrr}
\toprule
Shape & Run & Seed & Rounded TV & Original TV & Weighted TV & Gauge $D$ & Kish ESS \\
\midrule
Box & 1 & 2803189949 & 0.0142 & 0.5964 & 0.0116 & 0.0426 & 5\,504.1 \\
Box & 2 & 1096389489 & 0.0123 & 0.6000 & 0.0078 & 0.0295 & 5\,479.0 \\
Box & 3 & 1410973085 & 0.0156 & 0.5964 & 0.0126 & 0.0249 & 5\,540.1 \\
\midrule
Simplex & 1 & 486974039 & 0.0075 & 0.4787 & 0.0077 & 0.0236 & 8\,074.6 \\
Simplex & 2 & 4200550021 & 0.0097 & 0.4813 & 0.0056 & 0.0190 & 8\,046.2 \\
Simplex & 3 & 3352080951 & 0.0072 & 0.4776 & 0.0055 & 0.0233 & 8\,105.7 \\
\bottomrule
\end{tabular}
\end{table}

\begin{table}[!htbp]
\centering\small
\setlength{\tabcolsep}{4pt}
\caption{Exact moment references, estimates for each seeded run, and their medians. All observables are evaluated in mapped coordinates.}
\label{tab:seeded-exact-moments}
\begin{tabular}{lllrrrr}
\toprule
Shape & Run & Moment & Exact rounded & Unweighted & Exact original & Weighted \\
\midrule
Box & 1 & $\mathbb E[Y_{10}^2]/10^5$ & 3.5000 & 3.4705 & 3.3342 & 3.3866 \\
Box & 2 & $\mathbb E[Y_{10}^2]/10^5$ & 3.5000 & 3.5156 & 3.3342 & 3.3605 \\
Box & 3 & $\mathbb E[Y_{10}^2]/10^5$ & 3.5000 & 3.5390 & 3.3342 & 3.3833 \\
Box & Median & $\mathbb E[Y_{10}^2]/10^5$ & 3.5000 & 3.5156 & 3.3342 & 3.3833 \\
\midrule
Simplex & 1 & $\mathbb E[Y_{10}]$ & 92.403 & 90.917 & 99.967 & 98.860 \\
Simplex & 2 & $\mathbb E[Y_{10}]$ & 92.403 & 94.209 & 99.967 & 103.070 \\
Simplex & 3 & $\mathbb E[Y_{10}]$ & 92.403 & 89.194 & 99.967 & 96.868 \\
Simplex & Median & $\mathbb E[Y_{10}]$ & 92.403 & 90.917 & 99.967 & 98.860 \\
\bottomrule
\end{tabular}
\end{table}

The Metropolis-corrected synthetic runs form a separate experiment.
Table~\ref{tab:metropolis-validation} compares their errors against
original-coordinate areas with the i.i.d.\ references at matched ESS.
The corrected moment estimates were within $3.3$ Monte Carlo standard
errors of their analytical values.

\begin{table}[!htbp]
\centering\small
\setlength{\tabcolsep}{4pt}
\caption{Facet TV against the original-area target in the separate Metropolis-corrected experiment and its matched-ESS i.i.d. reference.}
\label{tab:metropolis-validation}
\begin{tabular}{lrr}
\toprule
Shape & Corrected BSB & i.i.d. reference \\
\midrule
Box & 0.017 & 0.024 \\
Simplex & 0.013 & 0.017 \\
\bottomrule
\end{tabular}
\end{table}

\subsection{Reflection-budget controls and timing}
\label{app:budget-controls}

\paragraph{Fixed-length comparison.}
We compare the exponential reflection law with a mixture of two adjacent
discrete uniform budgets, chosen to match the expected number of scheduled
additional reflections. A uniform budget on $\{0,\ldots,b\}$ has mean
$b/2$. To match mean $\mu$, put $b=\lfloor 2\mu\rfloor$ and mix the uniform
budgets with maxima $b$ and $b+1$, giving the latter weight $2\mu-b$.
Each chain has $100\,000$ draws with $L=1$. We paired seeds across
the two laws on each of five preprocessed inputs, with three seeds per
input. Runs were interleaved on one pinned CPU core.
Native sampling time includes setup inside the C++ sampler and excludes
subsequent binding diagnostics and preprocessing. All 30 chains met
the diagnostic thresholds. In Table~\ref{tab:matched-budget-summary},
the median minESS per native sampling second differs by $1.7$--$6.8\%$
relative to the exponential median. The exponential law has higher
efficiency on two inputs and the uniform mixture on three. Median
executed reflections per step differ by at most $0.27\%$.

\begin{table}[!htbp]
\centering\ifdefined\ARXIV\footnotesize\else\small\fi
\setlength{\tabcolsep}{4pt}
\caption{Matched-budget comparison. The dimension $d$ and retained facet count $m$ describe the preprocessed input. Time and minESS are the mean $\pm$ sample standard deviation over three seeds. Efficiency and executed reflections per step are medians.}
\label{tab:matched-budget-summary}
\begin{tabular}{lllrrrr}
\toprule
Model & $(d,m)$ & Law & Native time (s) & minESS & minESS/s & Reflections/step \\
\midrule
\textit{e\_coli\_core} & (24, 36) & Exp. & $0.589\pm 0.045$ & $15\,216.4\pm 537.6$ & 26\,942.75 & 9.01246 \\
\textit{e\_coli\_core} & (24, 36) & Uniform mixture & $0.592\pm 0.022$ & $15\,338.0\pm 512.6$ & 26\,442.50 & 9.01663 \\
\midrule
\textit{iLJ478} & (59, 96) & Exp. & $2.680\pm 0.091$ & $16\,644.4\pm 323.0$ & 6\,163.04 & 24.68526 \\
\textit{iLJ478} & (59, 96) & Uniform mixture & $2.743\pm 0.071$ & $16\,360.8\pm 199.4$ & 5\,858.58 & 24.74310 \\
\midrule
\textit{iAB\_RBC\_283} & (130, 188) & Exp. & $10.420\pm 0.217$ & $14\,754.5\pm 65.0$ & 1\,423.75 & 55.52461 \\
\textit{iAB\_RBC\_283} & (130, 188) & Uniform mixture & $10.317\pm 0.292$ & $15\,049.9\pm 281.2$ & 1\,463.13 & 55.50456 \\
\midrule
\textit{iJR904} & (232, 291) & Exp. & $27.345\pm 0.616$ & $14\,844.0\pm 191.6$ & 539.72 & 99.90464 \\
\textit{iJR904} & (232, 291) & Uniform mixture & $26.257\pm 0.056$ & $14\,446.0\pm 350.4$ & 548.83 & 99.81222 \\
\midrule
\textit{iAT\_PLT\_636} & (289, 593) & Exp. & $58.650\pm 0.423$ & $14\,297.6\pm 224.6$ & 243.42 & 124.55893 \\
\textit{iAT\_PLT\_636} & (289, 593) & Uniform mixture & $57.150\pm 0.469$ & $14\,828.6\pm 194.4$ & 259.96 & 124.88545 \\
\bottomrule
\end{tabular}
\end{table}

\begin{table}[!htbp]
\centering\ifdefined\ARXIV\footnotesize\else\small\fi
\setlength{\tabcolsep}{4pt}
\caption{The 15 paired seeds in the fixed-length comparison, giving all 30 native sampling times, full-chain minESS values, and audited executed reflections per transition. E denotes exponential and U the matched uniform mixture.}
\label{tab:matched-budget-runs}
\begin{tabular}{lrrrrrrrr}
\toprule
Model & Run & Seed & E time (s) & U time (s) & E minESS & U minESS & E refl. & U refl. \\
\midrule
\textit{e\_coli\_core} & 1 & 3563612326 & 0.640324 & 0.579348 & 14\,730.28 & 15\,319.40 & 9.01388 & 9.01663 \\
\textit{e\_coli\_core} & 2 & 2042139494 & 0.561386 & 0.616893 & 15\,125.28 & 14\,834.92 & 9.00588 & 8.99660 \\
\textit{e\_coli\_core} & 3 & 2377891045 & 0.563828 & 0.579807 & 15\,793.77 & 15\,859.65 & 9.01246 & 9.02450 \\
\midrule
\textit{iLJ478} & 1 & 1152526633 & 2.616770 & 2.661963 & 16\,843.42 & 16\,571.22 & 24.68526 & 24.74310 \\
\textit{iLJ478} & 2 & 301776450 & 2.784053 & 2.779993 & 16\,818.09 & 16\,174.69 & 24.71349 & 24.76736 \\
\textit{iLJ478} & 3 & 3473173170 & 2.640218 & 2.788493 & 16\,271.76 & 16\,336.62 & 24.67811 & 24.64448 \\
\midrule
\textit{iAB\_RBC\_283} & 1 & 2730073711 & 10.669402 & 10.250360 & 14\,753.43 & 15\,216.36 & 55.52461 & 55.47161 \\
\textit{iAB\_RBC\_283} & 2 & 2130676022 & 10.272781 & 10.064218 & 14\,820.01 & 14\,725.21 & 55.49832 & 55.50456 \\
\textit{iAB\_RBC\_283} & 3 & 312409480 & 10.317862 & 10.637469 & 14\,690.01 & 15\,208.04 & 55.58676 & 55.54092 \\
\midrule
\textit{iJR904} & 1 & 2869627117 & 27.943111 & 26.240210 & 15\,060.02 & 14\,401.39 & 99.90464 & 99.85388 \\
\textit{iJR904} & 2 & 2476622540 & 26.711616 & 26.212173 & 14\,694.81 & 14\,816.58 & 100.15073 & 99.56127 \\
\textit{iJR904} & 3 & 3518937243 & 27.379358 & 26.319732 & 14\,777.11 & 14\,120.16 & 99.87238 & 99.81222 \\
\midrule
\textit{iAT\_PLT\_636} & 1 & 2004043037 & 58.198906 & 56.692498 & 14\,476.15 & 14\,894.76 & 124.55893 & 124.63161 \\
\textit{iAT\_PLT\_636} & 2 & 2618920277 & 58.712018 & 57.128396 & 14\,045.44 & 14\,609.80 & 124.55120 & 124.88545 \\
\textit{iAT\_PLT\_636} & 3 & 3305706086 & 59.038979 & 57.630401 & 14\,371.10 & 14\,981.36 & 124.86255 & 124.90094 \\
\bottomrule
\end{tabular}
\end{table}

\paragraph{Cap and thinning controls.}
In a separate stopping-rule experiment we ran three trials per setting
on \textit{e\_coli\_core} and \textit{iLJ478}. We compared SB at $L=1$
and $L=d$ with six cap settings under each BSB budget law at $L=1$.
The runs checked the $300$\,s wall-time limit between batches.
Table~\ref{tab:cap-thinning-controls} gives the number of passing trials
and the median times and sample counts among those trials. Wall time from preprocessed inputs
includes diagnostics and prefix selection. Table~\ref{tab:repeated-sb-bsb}
gives variability for the direct comparison between SB at $L=d$ and
exponential BSB at the chosen cap. In particular, median wall time drops
from $1.2$ to $0.2$\,s on \textit{e\_coli\_core} and from $13.5$ to
$0.7$\,s on \textit{iLJ478}. The supplementary comparisons use their own
preprocessed inputs, whose retained facet counts and dimensions are
$(d,m)=(24,36)$ for \textit{e\_coli\_core} and $(59,96)$ for \textit{iLJ478}.

\begin{table}[!htbp]
\centering\small
\setlength{\tabcolsep}{4pt}
\caption{BSB cap and SB thinning controls. Passed is the number of trials meeting both diagnostics. Time is median sampler-call seconds among passing trials. Counts of generated draws $N_{\rm gen}$ and retained draws $N$ are also medians among passing trials. BSB uses $L=1$ and integer caps obtained by rounding up the displayed multiples of $d$. Zero reflections uses cap $1$.}
\label{tab:cap-thinning-controls}
\begin{tabular}{llrrrrrrrr}
\toprule
& & \multicolumn{4}{c}{\textit{e\_coli\_core}} & \multicolumn{4}{c}{\textit{iLJ478}} \\
\cmidrule(lr){3-6}\cmidrule(lr){7-10}
Setting & BSB law & Pass & Time (s) & $N_{\rm gen}$ & $N$ & Pass & Time (s) & $N_{\rm gen}$ & $N$ \\
\midrule
SB, $L=1$ & -- & 3/3 & 1.545 & 405\,000 & 402\,500 & 0/3 & -- & -- & -- \\
SB, $L=d$ & -- & 3/3 & 0.809 & 20\,000 & 18\,750 & 3/3 & 10.711 & 45\,000 & 42\,500 \\
\midrule
Zero reflections & Exp. & 3/3 & 1.248 & 385\,000 & 381\,875 & 0/3 & -- & -- & -- \\
Zero reflections & Uniform mixture & 3/3 & 1.443 & 435\,000 & 431\,875 & 0/3 & -- & -- & -- \\
$0.25d$ & Exp. & 3/3 & 0.245 & 60\,000 & 58\,125 & 3/3 & 1.164 & 60\,000 & 56\,875 \\
$0.25d$ & Uniform mixture & 3/3 & 0.256 & 60\,000 & 56\,875 & 3/3 & 1.114 & 55\,000 & 53\,750 \\
$0.5d$ & Exp. & 3/3 & 0.090 & 15\,000 & 14\,375 & 3/3 & 0.431 & 15\,000 & 12\,500 \\
$0.5d$ & Uniform mixture & 3/3 & 0.086 & 15\,000 & 15\,000 & 3/3 & 0.441 & 15\,000 & 13\,125 \\
$0.75d$ & Exp. & 3/3 & 0.074 & 10\,000 & 8\,125 & 3/3 & 0.379 & 10\,000 & 8\,125 \\
$0.75d$ & Uniform mixture & 3/3 & 0.073 & 10\,000 & 7\,500 & 3/3 & 0.386 & 10\,000 & 7\,500 \\
$d$ & Exp. & 3/3 & 0.089 & 10\,000 & 5\,625 & 3/3 & 0.241 & 5\,000 & 5\,000 \\
$d$ & Uniform mixture & 3/3 & 0.050 & 5\,000 & 5\,000 & 3/3 & 0.477 & 10\,000 & 5\,625 \\
$2d$ & Exp. & 3/3 & 0.079 & 5\,000 & 4\,375 & 3/3 & 0.407 & 5\,000 & 5\,000 \\
$2d$ & Uniform mixture & 3/3 & 0.081 & 5\,000 & 4\,375 & 3/3 & 0.425 & 5\,000 & 5\,000 \\
\bottomrule
\end{tabular}
\end{table}

\begin{table}[!htbp]
\centering\small
\setlength{\tabcolsep}{4pt}
\caption{Three stopping-rule repeats per sampler from preprocessed inputs. Wall time is the median. Sampler-call time and minESS on the retained prefix are means $\pm$ sample standard deviations.}
\label{tab:repeated-sb-bsb}
\begin{tabular}{llrrr}
\toprule
Model & Setting & Wall (s) & Sampler-call (s) & Retained minESS \\
\midrule
\textit{e\_coli\_core} & SB, $L=d$ & 1.2 & $0.755\pm 0.107$ & $1\,022.3\pm 10.3$ \\
\textit{e\_coli\_core} & BSB, $L=1$, $r^\ast=\lceil0.75d\rceil$ & 0.2 & $0.077\pm 0.006$ & $1\,055.0\pm 12.0$ \\
\midrule
\textit{iLJ478} & SB, $L=d$ & 13.5 & $10.287\pm 1.026$ & $1\,006.2\pm 1.1$ \\
\textit{iLJ478} & BSB, $L=1$, $r^\ast=\lceil0.75d\rceil$ & 0.7 & $0.382\pm 0.008$ & $1\,055.7\pm 10.2$ \\
\bottomrule
\end{tabular}
\end{table}

\paragraph{Original cap sweep.}
Figure~\ref{fig:budget} uses the fastest successful run for each model
and cap. All 16 non-Recon models have successful measurements through
$2d$, and 12 contribute at $10d$. Of the selected runs at $0.75d$, 15
generated $10\,000$ draws and one generated $15\,000$. At $d$, 14
generated $10\,000$ draws and two generated $5000$.

\paragraph{Work within a trajectory.}
Let $s=Ax$, $g=Av$, and $G=AA^\top$ for unit facet normals.
After a chord of length $\ell$ ending at facet $j$, retain
$\gamma=g_j$ and update
\[
    s\gets s+\ell g,\qquad
    v\gets v-2\gamma a_j,\qquad
    g\gets g-2\gamma G_{:j}.
\]
The next hit requires an $O(m)$ scan of the constraints, excluding
the previous facet. Starting a new transition recomputes the two
matrix--vector products in $O(md)$. After Gram construction, a
transition with $r$ additional reflections costs $O(md+rm)$.
The Gram matrix costs $O(m^2d)$ to build and occupies $O(m^2)$ storage
per walk object.

\subsection{Initialization and stopping diagnostics}
\label{app:initialization}

In the original benchmarks, a run uses one continuing chain with no
discarded burn-in. It is initialized at the first hit of a uniformly
directed ray from an interior point returned by the inscribed-ball
routine in feasibility mode. We report the smallest coordinate ESS
using the initial monotone sequence estimator, capped at the chain
length \citep{geyer92}. The largest coordinate $\hat R$ is the
Gelman--Rubin statistic computed from the two halves of this chain
without rank normalization \citep{Gelman92}.
Passing checkpoints satisfy $\mathrm{minESS}\ge1000$ and
$\max\hat R<1.1$. In the original metabolic benchmarks, a checkpoint
with $\mathrm{minESS}>1100$ triggers a search for a shorter passing
prefix. The supplementary cap and thinning controls also searched for
shorter prefixes at passing checkpoints with $\mathrm{minESS}\le1100$.
We distinguish the retained length $N$ from the generated length
$N_{\rm gen}$. Original sampler-call times cover all generated draws,
including Gram setup and the diagnostic pass inside the binding.
Checkpoint diagnostics on the accumulated chain and the prefix search
are outside that timer.

\paragraph{Independent random starts.}
On each of three metabolic polytopes we generated four independently
initialized BSB chains of $20\,000$ draws. We evaluated the maximum rank-normalized
folded-split $\hat R$ across coordinates and the maximum rank-normalized
split $\hat R$ over the five most visited facet indicators after discarding
$0\%$, $10\%$, and $50\%$ of each chain. Table~\ref{tab:random-start-checks}
shows the results. The maximum coordinate value is $1.00225$ and the
maximum facet-indicator value is $1.00019$.

\begin{table}[!htbp]
\centering\small
\setlength{\tabcolsep}{4pt}
\caption{Independent random starts. Four chains of $20\,000$ draws per model. Entries are maximum rank-normalized folded-split $\hat R$ over coordinates and maximum rank-normalized split $\hat R$ over the five most visited facet indicators.}
\label{tab:random-start-checks}
\begin{tabular}{lrrr}
\toprule
Model & Discarded & Coordinate $\hat R$ & Facet $\hat R$ \\
\midrule
\textit{e\_coli\_core} & 0\% & 1.00062 & 1.00006 \\
\textit{e\_coli\_core} & 10\% & 1.00066 & 1.00003 \\
\textit{e\_coli\_core} & 50\% & 1.00094 & 1.00019 \\
\midrule
\textit{iAT\_PLT\_636} & 0\% & 1.00099 & 1.00001 \\
\textit{iAT\_PLT\_636} & 10\% & 1.00096 & 1.00000 \\
\textit{iAT\_PLT\_636} & 50\% & 1.00163 & 1.00006 \\
\midrule
\textit{iJR904} & 0\% & 1.00087 & 1.00003 \\
\textit{iJR904} & 10\% & 1.00089 & 1.00003 \\
\textit{iJR904} & 50\% & 1.00225 & 1.00003 \\
\bottomrule
\end{tabular}
\end{table}

\paragraph{Dispersed starts.}
Separately, on the same three named models, four BSB chains of $20\,000$
steps per model started at the boundary hits of rays in directions
$\pm u_1,\pm u_2$ from the inner-ball centre. The rank-normalized multichain
$\hat R$ was at most $1.002$ over coordinates and $1.0002$ over the five
most visited facet indicators. Individual chain means were within $3.0$
Monte Carlo standard errors of the pooled means. Removing the first
$10\%$ or $50\%$ kept coordinate $\hat R\le1.002$ and moved pooled means
by at most $2.9$ standard errors.

\clearpage
\subsection{High-dimensional synthetic benchmarks}
\label{app:synthetic-scaling}

Table~\ref{tab:full_comparison} gives the original high-dimensional
synthetic results. BSB reaches the diagnostic thresholds on all 15
instances. None of the 11 recorded SB runs at $L=d$ reaches the thresholds.
Four instances have no recorded SB result.

\begin{table}[!ht]
\centering\footnotesize
\setlength{\tabcolsep}{3pt}
\renewcommand{\arraystretch}{1.1}
\caption{Fastest successful BSB configuration for each synthetic instance among $r^\ast\in\{0.5d,0.75d,d\}$, with $L=1$. Times are sampling-kernel seconds; $N$ is the retained passing prefix.}
\label{tab:full_comparison}
\begin{tabular}{lrrrrrr}
\toprule
& $d$ & $r^\ast$ & Time (s) & $N$ & minESS & $\max\hat R$ \\
\midrule
\multirow{5}{*}{\rotatebox[origin=c]{90}{Cube}} & 500 & $0.5d$ & 10.443 & 4\,499 & 1\,023.74 & 1.0088 \\
 & 1\,000 & $0.5d$ & 139.701 & 4\,655 & 1\,062.19 & 1.0078 \\
 & 1\,500 & $0.5d$ & 294.932 & 4\,936 & 1\,095.91 & 1.0067 \\
 & 2\,000 & $0.5d$ & 659.094 & 4\,655 & 1\,091.63 & 1.0087 \\
 & 2\,500 & $0.5d$ & 976.393 & 4\,936 & 1\,041.38 & 1.0059 \\
\midrule
\multirow{5}{*}{\rotatebox[origin=c]{90}{Simplex}} & 500 & $d$ & 20.023 & 8\,125 & 1\,024.44 & 1.0050 \\
 & 1\,000 & $d$ & 106.737 & 8\,311 & 1\,061.07 & 1.0063 \\
 & 1\,500 & $d$ & 323.019 & 8\,311 & 1\,036.35 & 1.0064 \\
 & 2\,000 & $0.75d$ & 1\,066.221 & 16\,250 & 1\,069.92 & 1.0045 \\
 & 2\,500 & $d$ & 1\,129.273 & 10\,000 & 1\,083.65 & 1.0069 \\
\midrule
\multirow{5}{*}{\rotatebox[origin=c]{90}{Birkhoff}} & 484 & $d$ & 19.621 & 8\,750 & 1\,023.30 & 1.0051 \\
 & 1\,024 & $d$ & 114.764 & 8\,874 & 1\,098.06 & 1.0086 \\
 & 1\,521 & $d$ & 390.249 & 8\,592 & 1\,056.82 & 1.0065 \\
 & 2\,025 & $d$ & 655.593 & 9\,437 & 1\,037.05 & 1.0063 \\
 & 2\,500 & $d$ & 1\,126.066 & 9\,437 & 1\,076.45 & 1.0059 \\
\bottomrule
\end{tabular}
\end{table}

\section{Reproducing the experiments}
\label{app:reproduce}

BSB and Running Shake-and-Bake are implemented in the open-source C++ library
\texttt{volesti}~\citep{volesti21}\footnote{\url{https://github.com/GeomScale/volesti/tree/27e0880c930d65a2e10d269e46f2900ca882e429}}.
The walks are in the directory \path{include/random_walks/}, files
\path{billiard_shake_and_bake_walk.hpp} and \path{shake_and_bake_walk.hpp}.

\paragraph{Synthetic polytopes.}
The examples in \path{examples/bsb_sampling} and
\path{examples/sb_sampling} sample cubes, simplices and Birkhoff polytopes
directly. Build them with \texttt{cmake . \&\& make} and run, for example,
\texttt{./billiardshakeandbake cube 10}.

\paragraph{Metabolic polytopes.}
These require preprocessing before sampling. Each model, e.g.\ from
BiGG~\citep{king2016bigg}, must be turned into a full-dimensional polytope
$\{y:Ay\le b\}$: remove redundant constraints, restrict the flux polytope to the
null space of the stoichiometric matrix, and round it with
\texttt{PolyRound}~\citep{PolyRound} (Section~\ref{sec:setup}). The resulting
$(A,b)$ is then sampled with the BSB walk ($L=1$, $r^\ast=0.75\,d$,
$\lambda=1$) or the Shake-and-Bake walk ($L=d$), applying the stopping rule of
Section~\ref{sec:setup}. Sampling times depend on the hardware, and $N$
varies from run to run.

\end{document}